\documentclass[a4paper,UKenglish,cleveref,autoref]{lipics-v2021}

\usepackage{amsfonts,amsmath,amssymb}
\usepackage{mathtools}
\usepackage{graphicx}
\usepackage{soul}
\usepackage{csquotes}
\usepackage{comment}
\usepackage[disable]{todonotes}
\usepackage{tikz}
\usetikzlibrary{automata,positioning}
\usetikzlibrary{decorations.pathreplacing}
\usepackage{marvosym}
\usepackage{forest}
\tikzset{
	every label/.append style={font=\scriptsize},
	my edge labels/.style={font=\scriptsize},
	dominant/.append style={label=below:$dominant$},
}
\usepackage{multicol}
\usepackage{float}
\usepackage{todonotes}

\usepackage{algorithm}
\usepackage[noend]{algpseudocode}
\usepackage{stackengine}

\newcommand{\cA}{\mathcal{A}}
\newcommand{\cB}{\mathcal{B}}
\newcommand{\cC}{\mathcal{C}}
\newcommand{\cD}{\mathcal{D}}

\newcommand{\cI}{\mathcal{I}}

\newcommand{\tup}[1]{\langle #1 \rangle}
\newcommand{\nat}[0]{\mathbb{N}}

\newcommand{\bbN}{\mathbb{N}}
\newcommand{\bbZ}{\mathbb{Z}}

\newcommand{\powerset}[1]{\mathcal{P}(#1)}
\newcommand{\set}[1]{\{#1\}}

\newcommand{\Set}[2]{\{ #1 \mid #2 \}}

\algrenewcommand{\Return}{\State\algorithmicreturn~}

\newcommand{\aitodo}[1]{\todo[inline,color=red!25,size=\small]{CLAUDE: #1}}
\newcommand{\shtodo}[1]{\todo[inline,color=cyan!25,size=\small]{SH: #1}}

\newcommand{\antodo}[1]{\todo[inline,color=orange!25,size=\small]{AN: #1}}

\newcommand{\gpttodo}[1]{\todo[inline,color=violet!15,size=\small]{GPT: #1}}

\newcommand{\Act}{\operatorname{Supp}}
\newcommand{\In}{\operatorname{In}}

\newcommand{\semto}[2]{\xrightarrow{#1}_{\mathrm{#2}}}
\newcommand{\sumto}[1]{\semto{#1}{SUM}}
\newcommand{\minto}[1]{\semto{#1}{MIN}}

\newcommand{\sem}{\mathrm{SEM}}
\newcommand{\Lmin}{L_{\mathrm{MIN}}}
\newcommand{\Ltree}{L_{\TREE}}
\newcommand{\Lsum}{L_{\mathrm{SUM}}}
\newcommand{\Lsem}{L_{\sem}}

\DeclareMathOperator{\Cov}{Cov}
\DeclareMathOperator{\Min}{\textsc{MinBasis}}

\newcommand{\SUM}{\mathrm{SUM}}
\newcommand{\MIN}{\mathrm{MIN}}
\newcommand{\TREE}{\mathrm{TREE}}

\newcommand{\Bnd}{\textsc{Bnd}}
\newcommand{\MinBasis}{\textsc{MinBasis}}
\newcommand{\lemaj}{\mathrel{\leq_{\mathrm{maj}}}}
\newcommand{\Ninf}{\bbN_\infty}

\newcommand{\binval}[1]{\operatorname{val}(#1)}
\newcommand{\capB}{\operatorname{cap}_B}
\newcommand{\Up}{\mathop{\uparrow}\nolimits\!}

\DeclareMathOperator{\Max}{Max}

\title{Alternation in One-Counter Nets}

\author{Shaull Almagor}{Technion, Israel}{shaull@technion.ac.il}{https://orcid.org/0000-0001-9021-1175}{}
\author{Adam Nice}{Technion, Israel}{adam.nice@campus.technion.ac.il}{}{}

\authorrunning{S. Almagor and A. Nice}

\Copyright{Shaull Almagor and Adam Nice}



\category{} 

\relatedversion{} 

\nolinenumbers 

\EventEditors{John Q. Open and Joan R. Access}
\EventNoEds{2}
\EventLongTitle{42nd Conference on Very Important Topics (CVIT 2016)}
\EventShortTitle{CVIT 2016}
\EventAcronym{CVIT}
\EventYear{2016}
\EventDate{December 24--27, 2016}
\EventLocation{Little Whinging, United Kingdom}
\EventLogo{}
\SeriesVolume{42}
\ArticleNo{23}

\begin{document}

\maketitle

\begin{abstract}
    One-Counter Nets (OCNs) are finite-state automata equipped with a
    non-negative integer counter that cannot be explicitly tested for zero.
    The counter represents a resource accumulated and consumed along a run.
    Motivated by branching extensions of Vector Addition Systems (a closely-related computational model), we
    introduce and study Alternating One-Counter Nets (AOCNs), in which a
    transition distributes the available counter among several
    continuations. All branches read the same input word and must accept.

    We first consider the $\TREE$ semantics, in which branches remain
    separate and each must accept using its own counter. Under the $\SUM$
    semantics, branches reaching the same state are merged and their
    counters are added. We also introduce the $\MIN$ semantics, which
    retains only the smallest arriving counter, and prove that it coincides with the $\TREE$ semantics for every AOCN. 

    We prove that $\TREE$ and $\SUM$ have incomparable expressive power.
    Under all three semantics, the recognized languages are closed under
    union and intersection, but not under complementation. Emptiness and
    universality are decidable under all three semantics. Emptiness is
    Ackermann-complete, and universality is Ackermann-complete under
    $\TREE$ and $\MIN$. For $\SUM$ universality, we establish an
    Ackermannian lower bound and a Hyper-Ackermannian upper bound, leaving
    its exact complexity open.
\end{abstract}

\newpage
\section{Introduction}
\label{sec:intro}
One-Counter Nets (OCNs) are finite-state automata equipped with a non-negative
integer counter that can be incremented and decremented, but cannot be
explicitly tested for zero. The counter represents a resource that is
accumulated and consumed along a run. OCNs can also be viewed as
one-dimensional Vector Addition Systems with States (1-VASS), equipped with
an input alphabet and accepting states. 
OCNs offer an attractive tradeoff between expressiveness and decidability: 
with the initial counter fixed to zero, universality (which is typically difficult) is Ackermann-complete. However, 
language inclusion is already undecidable~\cite{Hofman2018}, as well as deciding whether an OCN has an equivalent deterministic OCN~\cite{almagor2022determinization}.

A closely related model to OCN is \emph{Vector Addition Systems with States} (VASS). Indeed, OCNs can be viewed as one-dimensional VASS with an alphabet and accepting states.
Both OCNs and VASS are nondeterministic, representing many possible computations of a system. In recent years, however, there is growing interest in \emph{branching VASS} (BVASS), in which a notion of \emph{alternation}, called branching, is introduced. In a BVASS, 
transitions distribute the available resources among several continuations of the runs, all of which must succeed~\cite{verma2005karp,goller2016polynomial,cotton2017ml,demri2013covering,lazic2015nonelementary,figueira2017succinct,clemente2017timed,biziere2025reachability}.
Thus, the branches share the resources available before the transition.
Reachability, coverability, and boundedness for BVASS in dimension one are
P-complete when numerical inputs, including the supplied configurations,
are encoded in unary~\cite{goller2016polynomial}.

Alternation has also been introduced into related quantitative models, e.g., weighted automata~\cite{almagor_max_2011,kostolanyi2018alternating}. Unlike branching, however, the motivation there is to give a quantitative meaning to universal branches.

Motivated by this resource-sharing interpretation, we introduce and study
\emph{Alternating One-Counter Nets} (AOCNs). In an AOCN, a transition reads an input letter, changes the counter by an integer weight, and distributes the resulting non-negative value among its successor states. The choice of transition and the distribution are nondeterministic, but \emph{every} successor must accept the remaining input. All branches read the same word, consuming
the same letter at each step. This synchronization distinguishes our
language-recognition setting from the unlabelled computation trees of BVASS.

In classical finite automata on finite words, alternation does not add
expressive power and can be removed using a subset construction. This result is established by the following observation: when two branches reach the same state $q$ after reading the same prefix, retaining a single ``copy'' of $q$ suffices: both must accept the same
remaining suffix. In contrast, in an AOCN the branches may carry different
counter values. Their future behavior therefore depends on the resources
available to each of them, and it is no longer immediate how these
obligations should be combined (if at all).

To resolve this, we consider two natural semantics: the \emph{$\TREE$ semantics}, where separate branches remain separate, and the \emph{$\SUM$ semantics}, where branches that arrive in the same state pool their counter value.
Thus, in the $\TREE$ semantics, each branch must accept the remaining suffix using its own counter. This gives a direct interpretation of alternation with shared resources: a transition divides the available counter among its children, and each child must satisfy its own obligation. 
In the \emph{$\SUM$  semantics}, the continuation of merged branches can use the pooled resource, and only a single continuation needs to survive, with the aggregated counter.

The following example demonstrates the two semantics.

\begin{example}
    \label{xmp:intro}
    Consider the AOCN in \cref{fig:intro-example}, starting with counter zero.
    Reading $a$ adds two units and splits them between $p$ and $r$.
    Suppose each receives one unit. Both branches read $b$ without changing
    their counters, and then read $c$ and arrive at $s$.
    Under $\TREE$, the two copies of $s$ remain separate, each with one unit.
    Neither can take the transition on $d$, which costs two units. Under
    $\SUM$, the copies merge and their counters add to two, enabling that
    transition. No initial split can make the word accepted under $\TREE$:
    both branches would need at least two units, but only two units are
    available in total. Thus, $abcd$ is accepted under $\SUM$  but rejected
    under $\TREE$.

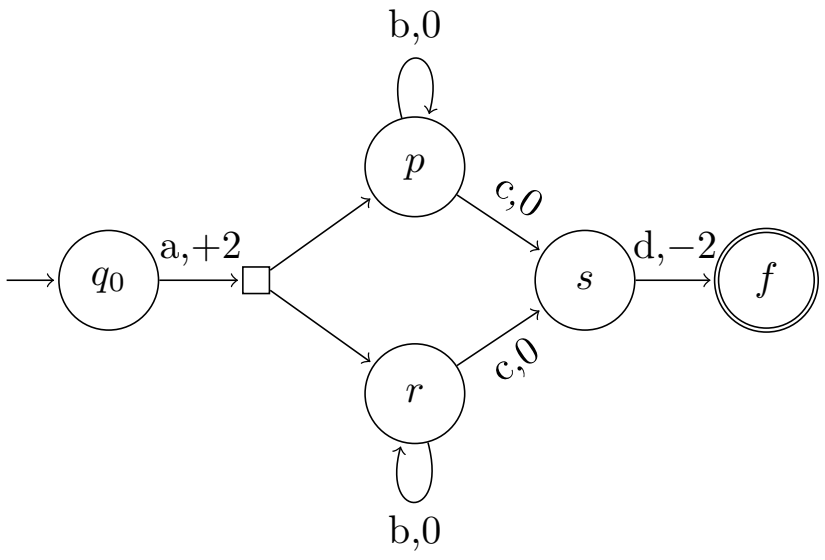
\begin{figure}[ht]
    \centering
    \captionsetup{justification=raggedright}
    \scalebox{0.75}{%
    \begin{tikzpicture}[shorten >=1pt,node distance=3cm,on grid,auto,initial text={}]
    \node at (0,0) [state,initial] (q_a) {$q_0$};
    \node at (1.3,0) [draw,rectangle] (u_a){};
    \node at (2.7,1) [state] (q_b+) {$p$};
    \node at (2.7,-1) [state] (q_b-) {$r$};
    \node at (4.2,0) [state] (q_c) {$s$};
    \node at (5.8,0) [state,accepting] (u_c) {$f$};

    \path[every node/.style={sloped,anchor=south,auto=false}, ->]
    (q_a) edge node {a,$+2$} (u_a)
    (u_a) edge (q_b+)
    (u_a) edge (q_b-)
    (q_b+) edge [loop above] node {b,$0$} (q_b+)
    (q_b-) edge [loop below] node [below] {b,$0$} (q_b-)
    (q_b+) edge node {c,$0$} (q_c)
    (q_b-) edge node [below] {c,$0$} (q_c)
    (q_c) edge node {d,$-2$} (u_c);
    \end{tikzpicture}}
    \captionof{figure}{An AOCN demonstrating the difference between the $\TREE$
    and $\SUM$  semantics.}
    \label{fig:intro-example}
\end{figure}
    
\end{example}

The aggregation of the counter in the $\SUM$ semantics is natural in certain settings (e.g., when the counter is a shared resource). However, other settings may give rise to different types of aggregation. Specifically, we consider the  \emph{$\MIN$  semantics}, which merges branches at the same state by retaining their smallest counter. 
This captures independent branching: any suffix accepted from the smallest counter can also be accepted from each larger one. 
We prove that the $\MIN$  and $\TREE$ semantics in fact coincide, and use this to reason about decision problems for this model.

Having defined the two semantics, we conduct the standard study for them: what closure properties they admit, what is their expressive power, and what are their algorithmic properties. 
A particularly natural question is whether $\TREE$ and $\SUM$  recognize the same classes of languages. We show that these classes are incomparable, which requires the development of several pumping arguments for AOCNs.

Due to space constraints, most proofs appear in the appendix.
\section{Preliminaries}
\label{sec:prelim}
For a set $A$, we denote by $\powerset{A}$ the powerset of $A$. We often consider subsets of $\powerset{A}$, and refer to them as ``families''.
Let $\leq$ be a partial order on $A$. An \emph{antichain} is a subset whose distinct elements are pairwise incomparable. The order $\leq$ is a \emph{well-quasi-order} (w.q.o.) if every infinite sequence $x_0,x_1,\ldots$ contains indices $i<j$ with $x_i\leq x_j$. For partial orders, this is equivalent to having neither an infinite strictly descending chain nor an infinite antichain. Dickson's lemma states that $\bbN^d$, ordered componentwise, is a w.q.o.
In several places we use the framework of \emph{{controlled bad sequences}}~\cite{figueira2011ackermannian,abriola2015linearizing,balasubramanian2020complexity} to obtain quantitative bounds on their length.

We start by defining the syntax of alternating OCNs.
\begin{definition}[AOCN] \label{def:AOCN}
An \emph{Alternating One-Counter Net} (AOCN) is a tuple
$\cA=\tup{Q,\Sigma,\cI,\Delta,F}$, where $Q$ is a finite set of \emph{states}, $\Sigma$ is a finite \emph{alphabet}, {$F\subseteq Q$ is the set of \emph{accepting states}},
    $\cI\subseteq\powerset{Q}$
    is a family of initial sets, and
    $\Delta\subseteq Q\times\Sigma\times\bigl(\powerset{Q}\setminus\{\emptyset\}\bigr)\times\bbZ$
    is a finite transition relation.
\end{definition}
When $\cI=\{\{q_0\}\}$ for some $q_0\in Q$, we write
    $\cA=\tup{Q,\Sigma,q_0,\Delta,F}$ and refer to $q_0$ as the
    \emph{initial state}.
Intuitively, at state $q$, a transition $(q,a,S,z)\in\Delta$ reads the letter $a$, changes the counter by $z$, and creates one ``branch'' of the run to each state in $S$. 
The counter value is distributed nondeterministically among these branches.

We write $|\cA|=\max\bigl(\{0\}\cup\{|z|:(q,a,S,z)\in\Delta\}\bigr)$ for the maximum absolute transition weight.

We first define the $\TREE$  semantics, in which different branches remain
separate even when they reach the same state.
\begin{definition}[Run tree]
    \label{def:run-tree}
    Let $\cA=\tup{Q,\Sigma,\cI,\Delta,F}$ be an AOCN, let
    $w=a_1\cdots a_n\in\Sigma^*$, and let $(q,v)\in Q\times\bbN$.
    A \emph{run tree of $\cA$ over $w$ from $(q,v)$} is a finite
    directed tree whose nodes are labelled by pairs in $Q\times\bbN$
    and whose leaves all have depth $n$. The root has depth $0$ and
    label $(q,v)$. For every node of depth $i<n$ labelled $(p,x)$,
    there are a transition $(p,a_{i+1},S,z)\in\Delta$ and a function
    $d:S\to\bbN$ satisfying $\sum_{s\in S}d(s)=x+z$,
    such that the node has exactly one child labelled $(s,d(s))$
    for each $s\in S$, and no other children.
    The run tree is \emph{accepting} if the state component of every
    leaf belongs to $F$.
\end{definition}

The requirement that all counter labels belong to $\bbN$ ensures that
the updated counter is non-negative and is distributed in full among
the children.

For an initial set $I\in\cI$, a \emph{run forest over $w$ from $I$}
consists of one run tree over $w$ from $(q,0)$ for each $q\in I$.
It is accepting if every tree in the forest is accepting. We define
$\Ltree(\cA)$ to be the set of words admitting an accepting
run forest from some $I\in\cI$.
For $w=\varepsilon$, each tree consists only of its root, so the forest
from $I$ is accepting exactly when $I\subseteq F$.
For $I=\emptyset$, the forest is empty and is accepting for every word.

We now turn to configuration-based semantics. Unlike a run tree,
a configuration retains at most one counter value for each state. We first
define configurations and then specify how the $\SUM$ and $\MIN$ semantics
combine contributions arriving at the same state.
Let $\bot\notin \bbN$ be a special symbol, and for a set $X$, denote $X_\bot=X\cup\{\bot\}$.
\begin{definition}[Configuration]
    A \emph{configuration} of an AOCN $\cA$ is a function
    $c:Q\to\bbN_\bot$.
    We denote the set of \emph{active states} in $c$ by
    $\Act(c)=\{q\in Q\mid c(q)\neq\bot\}=c^{-1}(\bbN)$.
\end{definition}
For every $I\in\cI$, the corresponding \emph{initial configuration}
$c_I$ is given by $c_I(q)=0$ for $q\in I$ and $c_I(q)=\bot$ for $q\notin I$.
A configuration is called \emph{initial} if it is equal to $c_I$ for some
$I\in\cI$.

For configurations $c$ and $c'$, we write $c\leq c'$ if
$\Act(c)=\Act(c')$ and $c(q)\leq c'(q)$ for every $q\in\Act(c)$.
In particular, configurations with different sets of active states are
incomparable.

For a configuration $c$, define its norm by
$\|c\|_\infty=\max(\{c(q)\mid q\in\Act(c)\}\cup\set{0})$.

Consider a configuration $c$ and a letter $a\in \Sigma$. Recall that intuitively, from each state we take a transition and redistribute the counter to the successor states.  
An \emph{$a$-distribution} from $c$ specifies a transition for each
active state and how its updated counter is distributed among the selected
successors. Formally, it consists, for every $q\in\Act(c)$, of a transition
$(q,a,S_q,z_q)\in\Delta$ and a function $d_q:S_q\to\nat$ such that
$\sum_{p\in S_q}d_q(p)=c(q)+z_q$. For each $p\in S_q$, the value $d_q(p)$
is the counter sent from $q$ to $p$.

An $a$-distribution specifies the contribution from each active
source to each selected successor. To obtain a configuration, we must decide
how to combine contributions arriving at the same state. The $\SUM$ semantics
pools these resources. The $\MIN$ semantics retains their minimum, reflecting
the requirement that all branches must accept independently. We formalize
both rules below and justify the connection between $\MIN$ and $\TREE$  in
\cref{sec:tree-min-equivalence}.

\begin{definition}[$\SUM$ and $\MIN$ semantics]
	\label{def:sum min semantics}
	Consider a configuration $c$, a letter $a\in\Sigma$, and an $a$-distribution from $c$, consisting of transitions $(q,a,S_q,z_q)$ and functions $d_q$ for every $q\in\Act(c)$.
For each $p\in Q$, let $\In(p)=\{q\in\Act(c):p\in S_q\}$ be the set of active source states whose chosen transitions have $p$ as a successor.
	\begin{itemize}
		\item The next \emph{$\SUM$-induced configuration} is $c'$ given by
		$c'(p)=\sum_{q\in \In(p)} d_q(p)$ if $\In(p)\neq\emptyset$, and $c'(p)=\bot$ otherwise.
		We denote $c\sumto{a}c'$.
		\item The next \emph{$\MIN$-induced configuration} is $c'$ given by
		$c'(p)=\min_{q\in \In(p)} \{d_q(p)\}$ if $\In(p)\neq\emptyset$, and $c'(p)=\bot$ otherwise.
		We denote $c\minto{a}c'$.
	\end{itemize}
\end{definition}

\begin{definition}
	Let $w=a_1\cdots a_n\in\Sigma^*$. A \emph{$\SUM$ run} of $\cA$ over $w$
	is a sequence of configurations $c_0,c_1,\ldots,c_n$ such that
	$c_{i-1}\sumto{a_i}c_i$ for every $1\leq i\leq n$.
	A \emph{MIN run} is defined analogously, using
	$c_{i-1}\minto{a_i}c_i$.
	
	A configuration $c$ is \emph{accepting} if $\Act(c)\subseteq F$, and a
	run is accepting if its final configuration is accepting.
	
	We denote by $\Lsum(\cA)$ and $\Lmin(\cA)$ the sets
	of words that admit an accepting {$\SUM$ run} and an accepting MIN run,
	respectively, whose first configuration is an initial configuration.
\end{definition}
When a result holds for both configuration-based semantics,
$\SUM$ and $\MIN$, we use $\sem$ for either choice (e.g., $\Lsem$).

\subsection{Examples of AOCNs}
\label{sec:examples}
We give {examples of AOCNs that} are also used later to establish expressiveness results.
In the displayed languages, all exponents range over $\bbN$.

\begin{figure}[t]
	\captionsetup{justification=raggedright}
	\begin{minipage}[b]{0.39\textwidth}
		\centering
		\scalebox{0.8}{%
		\begin{tikzpicture}[shorten >=1pt,node distance=3cm,on grid,auto,initial text={}]
			\node at (0,0) [state,initial,accepting] (q_a)  {$q_a$};
			\node at (1.5,0) [draw,rectangle] (u_a){};
			\node at (3.1,1) [state,accepting] (q_b+) {$q_b^+$};
			\node at (3.1,-1) [state,accepting] (q_b-) {$q_b^-$};
			\node at (5,1) [state,accepting] (q_c-) {$q_c^-$};
			\node at (5,-1) [state,accepting] (q_c+) {$q_c^+$};

			\path[every node/.style={sloped,anchor=south,auto=false}, ->]
			(q_a) edge [loop above] node {a, $+1$} ()
			(q_a) edge  node {a,+1} (u_a)
			(u_a) edge (q_b+)
			(u_a) edge (q_b-)
			(q_b+) edge [loop above] node {b, $+1$} ()
			(q_b-) edge [loop below] node [below] {b, $-1$} ()
			(q_b+) edge  node {c,$-1$} (q_c-)
			(q_b-) edge  node {c,$0$} (q_c+)
			(q_c-) edge [loop above] node {c, $-1$} ()
			(q_c+) edge [loop below] node [below] {c, $0$} ()
			;
		\end{tikzpicture}}
		\caption{An AOCN $\cA$ with ${\Lsum(\cA)=\Lmin(\cA)}=\{a^nb^mc^k \mid m,k \leq n\}$. The symbol $\Box$ represents a universal transition, and all states are accepting.}
		\label{fig: a^nb^mc^k-AOCN}
	\end{minipage}\hfill
	\begin{minipage}[b]{0.29\textwidth}
		\centering
		\scalebox{0.8}{%
		\begin{tikzpicture}[shorten >=1pt,node distance=3cm,on grid,auto,initial text={}]
			\node at (0,0) [state,initial,accepting] (q_0)  {$q_0$};
			\node at (1.5,0) [draw,rectangle] (u_a){};
			\node at (3.1,1) [state,accepting] (q_1) {$q_1$};
			\node at (3.1,-1) [state,accepting] (q_2) {$q_2$};
			\path[every node/.style={sloped,anchor=south,auto=false}, ->]
			(q_0) edge [loop above] node {a, $+1$} ()
			(q_0) edge  node {b,-2} (u_a)
			(u_a) edge (q_1)
			(u_a) edge (q_2)
			(q_1) edge [bend right=25] node {b,-1} (u_a)
			(q_2) edge [bend left=25] node [below = 0cm] {b,-1} (u_a)
			;
		\end{tikzpicture}}
		\caption[An AOCN with exponential requirements under the $\TREE$  semantics.]
		{The AOCN $\cA_{\log}$ with
		$\Ltree(\cA_{\log})=\{\varepsilon\}\cup
		\Set{a^nb^m}{n\geq1,\ \log_2 n\geq m}$.}
		\label{fig: log-tree-AOCN}
	\end{minipage}\hfill
	\begin{minipage}[b]{0.29\textwidth}
		\centering
		\scalebox{0.8}{%
		\begin{tikzpicture}[shorten >=1pt,node distance=3cm,on grid,auto,initial text={}]
			\node at (0,0) [state,initial,accepting] (q_a) {$q_a$};
			\node at (1.5,0) [draw,rectangle] (u_a) {};
			\node at (3.2,1) [state,accepting] (p) {$p$};
			\node at (3.2,-1) [state,accepting] (q) {$q$};
			\path[every node/.style={sloped,anchor=south,auto=false}, ->]
			(q_a) edge [loop above] node {$a,+1$} ()
			(q_a) edge node {$a,+1$} (u_a)
			(u_a) edge (p)
			(u_a) edge (q)
			(p) edge [loop above] node {$b,+1$} ()
			(q) edge [loop below] node [below] {$b,-1$} ()
			(p) edge [bend right] node {$b,0$} (u_a)
			;
		\end{tikzpicture}}
		\caption{An AOCN $\cA_\square$ with $\Lsum(\cA_\square)=\{a^n b^m\mid m\leq n(n+1)/2\}$.}
		\label{fig:sum-quadratic-AOCN}
	\end{minipage}
\end{figure}

\begin{example} \label{exm: a^nb^mc^k-AOCN}
	Consider the AOCN $\cA$ in \cref{fig: a^nb^mc^k-AOCN}. We have that $\Lmin(\cA)=\Lsum(\cA)=\Set{a^nb^mc^k}{m,k \leq n}$.
	Intuitively, upon reading $a^nb^mc^k$ with $m+k>0$, the run splits from $q_a$ on the last $a$, distributing a total counter value of $n$. At least $m$ of the counter needs to be sent to $q_b^-$ in order to survive $b^m$, so $n\ge m$. Thus, $q_b^+$ receives at most $n-m$, but is then charged with $+m$, ending at most at $n$. Finally, in order to survive $c^k$ in $q_c^-$ we need $n\ge k$. Conversely, when $m,k\leq n$ and $m+k>0$, sending exactly $m$ to $q_b^-$ and $n-m$ to $q_b^+$ leaves counters $0$ and $n$, respectively, after $b^m$, allowing the run to read $c^k$ and accept. Words with $m=k=0$, including $\varepsilon$, are accepted by staying in $q_a$.
\end{example}

\begin{example} \label{exm: log-tree-AOCN}
Consider the AOCN $\cA_{\log}$ in \cref{fig: log-tree-AOCN}. 
Under the $\TREE$  semantics, we have
$\Ltree(\cA_{\log})=\{\varepsilon\}\cup\Set{a^nb^m}{n,m\in\bbN,\ n\geq1,\ \log_2 n\geq m}$.
Intuitively, reading $a^n$ charges the counter at $q_0$ to $n$.
Each $b$ splits the run into two branches, which must share the counter
remaining after the transition cost. Balanced splits allow the branches
to survive longest. The resulting binary branching makes the counter
needed for a $b$-suffix grow exponentially with its length, yielding the
logarithmic bound on $m$.

In \cref{sec:tree-min-equivalence}, we show that
$\Ltree(\cA)=\Lmin(\cA)$ for every AOCN $\cA$.
Thus the language above is also recognized by $\cA_{\log}$ under
the $\MIN$ semantics.
\end{example}

\begin{example} \label{exm: sum-AOCN}
	Consider the AOCN $\cA_\square$ in \cref{fig:sum-quadratic-AOCN}.
	We have that ${\Lsum(\cA_\square)}=\set{a^n b^m \mid m\leq \frac{n(n+1)}2}$.

	Indeed, a run that reads any $b$ must split from $q_a$ on the last $a$, distributing a total counter value of $n$ between $p$ and $q$. During the $b$-phase, taking the loop at $p$ preserves the total counter value, whereas taking its universal transition decreases the total by one. In either case, the counter at $q$ must be positive before the step. While the total is $t$, each loop step decreases the counter at $q$ by one. Thus, there can be at most $t$ steps before the run stops or the next universal transition is taken, including that transition. The total then decreases to $t-1$, so every run reads at most $n+(n-1)+\cdots+1=n(n+1)/2$ letters $b$.

	Conversely, these blocks of lengths $n,n-1,\ldots,1$ are realized by initially allocating everything to $q$ and, in each block of length $t$, taking $t-1$ loop steps followed by a universal step sending everything from $p$ to $q$; all prefixes are accepting since all states are accepting.
\end{example}

\subsection{Equivalence of TREE and MIN Semantics}
\label{sec:tree-min-equivalence}
The $\SUM$ and $\TREE$  semantics treat merging branches differently. Under $\SUM$, their counters can be pooled. Under $\TREE$, the branches remain separate and must each accept the remaining word. The $\MIN$ rule captures the latter requirement: among branches at the same state, the branch with the least counter imposes the strongest constraint. Any continuation possible from that counter is also possible from a larger one, since surplus counter can be passed to successors.


\begin{theorem}\label{thm: tree=min}
For every AOCN $\cA$, we have $\Ltree(\cA)=\Lmin(\cA)$.
\end{theorem}

\section{Closure Properties}
\label{sec:closure}
\cref{exm: a^nb^mc^k-AOCN}, together with the equivalence of
$\TREE$  and $\MIN$, shows that AOCNs under all three semantics are
strictly more expressive than nondeterministic OCNs. Indeed, OCNs
cannot recognize the language
{$\Set{a^nb^mc^k}{n\geq m,\ n\geq k}$~\cite{almagor2022determinization}.}

We now turn to closure properties. Nondeterminism gives closure
under union, as for OCNs, while alternation also gives closure under
intersection, a property that OCNs do not have. We prove that the
$\SUM$  and $\MIN$  language classes are closed under union and
intersection, but not under complementation. By \cref{thm: tree=min},
the same results hold for $\TREE$.
For union we take the disjoint union of the two AOCNs, and for intersection we additionally take as initial sets all unions of an initial set of $\cA$ and an initial set of $\cB$, so that both components run in parallel (see \cref{app:closure union intersection}).

\begin{theorem}
    \label{thm:AOCNs closed under union and intersection}
    Let
    $\cA=\tup{Q_\cA,\Sigma,\cI_\cA,\Delta_\cA,F_\cA}$ and
    $\cB=\tup{Q_\cB,\Sigma,\cI_\cB,\Delta_\cB,F_\cB}$
    be AOCNs.
There exist AOCNs $\cC$ and $\cD$ such that, for each $\sem\in\{\MIN,\SUM\}$,
    $\Lsem(\cC)=\Lsem(\cA)\cup \Lsem(\cB)$ and $\Lsem(\cD)=\Lsem(\cA)\cap \Lsem(\cB)$.
\end{theorem}
%
%
    
In the remainder of the section, we show that AOCNs are not closed under complementation. In broad strokes, this follows from the same reason that OCNs are not closed under complementation, namely \emph{monotonicity}: increasing the counter values of a configuration cannot prevent a run from continuing.
Combining this property with a bound on controlled bad sequences yields the pumping argument below.
Monotonicity holds since the excess counter at each active state can simply be passed to one of its successors (see \cref{app:monotonicity}).

\begin{lemma}[Monotonicity] \label{lem:monotonicity}
    Let $c,\hat c$ be configurations such that $c\leq\hat c$, and let
    $a\in\Sigma$.
    If $c\semto{a}{\sem}c'$, then there exists a configuration $\hat c'$ such that
    $\hat c\semto{a}{\sem}\hat c'$ and $c'\leq\hat c'$. 
\end{lemma}

\begin{corollary}\label{cor:run monotonicity}
    Under either semantics, if $c_0,c_1,\ldots,c_n$ is a run
    over $w=a_1\cdots a_n$ and $\hat c_0\geq c_0$, then there exists a run
    $\hat c_0,\hat c_1,\ldots,\hat c_n$ over $w$ such that
    $\hat c_i\geq c_i$ for every $0\leq i\leq n$.
\end{corollary}

\shtodo{add text about pumping and remove proof of Lemma 14.}

By Dickson's lemma, the configuration order is a well-quasi-order. 
A sequence $c_0,\ldots,c_{\ell-1}$ is called \emph{bad} if $c_i\not\leq c_j$
whenever $i<j$. We use the controlled bad-sequence bounds of
Figueira et al.~\cite[Proposition~5.2]{figueira2011ackermannian}
to obtain a quantitative bound on its length.
Recall that $|\cA|$ is the maximal absolute transition
weight in $\cA$. 
Let $f_{\cA}(x)=|Q|(|\cA|+1)x+1$.
A sequence $c_0,\ldots,c_{\ell-1}$ is \emph{$d$-controlled} with respect
to $f_{\cA}$ if
$\|c_i\|_\infty<f_{\cA}(i+d)$ for every $i$.
The configuration space can be thought of as the disjoint union
$\bigsqcup_{S\subseteq Q}\bbN^S$, where the component indexed by $S$
consists of the configurations whose active states are exactly $S$.
The length bounds of~\cite{figueira2011ackermannian} for such disjoint
unions give an Ackermannian upper bound, denoted $\chi(\cA,d)$, on the number of configurations
in a $d$-controlled bad sequence. 
In particular, $\chi(\cA,d)$ depends only on $|Q|$, $|\cA|$, and $d$.

Monotonicity gives rise to a notion of pumping, which requires a repetition of configurations in the following sense: for a run $c_0,c_1,\ldots, c_n$ over  $w=a_1\cdots a_n$ and $0\leq i<j\leq n$, we call the segment $c_i,c_{i+1},\ldots,c_j$ an \emph{up-cycle} if $c_i\leq c_j$.

\begin{lemma} \label{lem: longest-antichain}
	Let $\cA$ be an AOCN and $d\in\bbN$.
	Every $\SUM$  or $\MIN$  run $c_0,c_1,\ldots,c_n$ with
	$\|c_0\|_\infty\leq d$ and $n\geq\chi(\cA,d)$ contains an
	up-cycle.
\end{lemma}
\antodo{the proof of this should move to the appendix.}
\begin{proof}
	Observe that the total counter value is initially at most $|Q|d$
	and increases by at most $|Q|\cdot|\cA|$ per step under either
	semantics: redistribution preserves the total under $\SUM$, while
	taking minima can only decrease it. Hence, for every $0\leq i\leq n$,
	we have $\|c_i\|_\infty\leq |Q|d+i\cdot|Q|\cdot|\cA|<f_{\cA}(i+d)$.
	Thus the run is $d$-controlled. Since $n\geq\chi(\cA,d)$, its
	$n+1$ configurations exceed the maximum length of a $d$-controlled
	bad sequence. Hence there are indices $i<j$ with $c_i\leq c_j$,
	giving an up-cycle.
\end{proof}

We can now exhibit a language that no AOCN recognizes under either semantics.
Intuitively, for large enough $N$, an accepting run on $a^Nb^N$ contains an up-cycle while reading $a^N$. Pumping this up-cycle preserves acceptance by monotonicity, and yields an accepted word $a^{N'}b^N$ with $N'>N$ (see \cref{app:not geq language}).

\begin{lemma}
\label{lem:not-geq-language}
For every AOCN $\cA$  we have that
$\Lsem(\cA)\neq\{a^n b^m\mid n\leq m\}$
for every $\sem\in \{\SUM, \MIN\}$.
\end{lemma}

Finally, note that the language $L_>=\{a^nb^m\mid n>m\}$ is recognizable by an OCN, and in particular by an AOCN. Note that $\overline{L_>}\cap a^*b^*=\{a^n b^m\mid n\leq m\}$. Since AOCNs are closed under intersection, and regular languages are also recognizable by AOCNs in either semantics, by \cref{lem:not-geq-language} we conclude the following.

\begin{corollary}
\label{cor: AOCN not closed complementation}
    AOCNs are not closed under complementation under either the $\SUM$  or the
    $\MIN$  semantics.
\end{corollary}

\section{Model Comparison}\label{sec:model-comparison} 
In this section we compare the expressive power of the different semantics of AOCNs.
Specifically, we show that the two classes are incomparable. Specifically, we show that there is a language that is recognizable by an AOCN in the $\TREE$ semantics and not in the $\SUM$ semantics, and a language recognizable by an AOCN in the $\SUM$ semantics and not in the $\MIN$ semantics.
By \cref{thm: tree=min}, the $\TREE$ and $\MIN$ semantics {agree on every AOCN; thus} the above gives a full picture of the comparability between the three interpretations.

While our focus is on the classes of languages recognized by the semantics, we point out a relationship of the two semantics over a specific AOCN:
\begin{remark}[$\Lmin(\cA)\subseteq \Lsum(\cA)$]
\label{rmk:language-containment-min-sum}
    For every AOCN $\cA$ we have 
        $\Lmin(\cA)\subseteq \Lsum(\cA)$.
    Indeed, an $a$-distribution that induces a configuration $c'$ under the
    $\MIN$ semantics induces, under the SUM semantics, a configuration
    $\hat c'\geq c'$, since the sum of a nonempty collection of
    non-negative values is at least its minimum. By \cref{lem:monotonicity},
    this additional counter value can be carried through the remainder of
    the run. Repeating this argument at every step transforms any accepting
    MIN run into an accepting SUM run over the same word.
\end{remark}

\subsection{$\TREE$ is not contained in $\SUM$}
\label{subsec:min-not-contained-sum}
The logarithmic language in \cref{exm: log-tree-AOCN} seems like a natural candidate for a language that is not $\SUM$-recognizable. However, proving this remains out of reach. Nonetheless, slightly tweaking this example gives an extra degree of freedom that suffices to obtain this separation.

Roughly speaking, \cref{exm: log-tree-AOCN} lets the $b^m$ suffix pose a ``requirement'' {on the length of the} $a^n$ prefix that grows exponentially. 
We refine this example by allowing the suffix to specify a binary number. This allows the length-$m$ suffix to dictate $2^m$ distinct counter thresholds, which we can leverage to complete the proof.

\subsubsection{A binary refinement of \cref{exm: log-tree-AOCN}}
We start by presenting the tweaked example. 
For a binary word $w=d_0d_1\cdots d_{m-1}\in\{0,1\}^*$ we denote its binary value (in reverse binary notation) as $\binval{w}=\sum_{j=0}^{m-1}d_j2^j$.
Thus the first bit is the least significant one, and
$\binval{\varepsilon}=0$. Trailing zeros are permitted as
padding: $\binval{w0^t}=\binval{w}$ for every
$t\in\bbN$.
An equivalent recursive characterization of $\binval{w}$ is the following:
for $d\in\{0,1\}$ and $w\in\{0,1\}^*$ we have $\binval{dw}=d+2\binval{w}$.

Consider the language
$L_{\mathrm{bin}}=\Set{a^n w}{n\in\bbN,\ w\in\{0,1\}^*,\ \binval{w}\leq n}$.
That is, the unary number in the prefix is at least the value of the binary number
in the suffix.
We start by showing that $L_{\mathrm{bin}}$ is recognizable by a $\TREE$ AOCN.

\begin{example}[Binary language]
	\label{exm:binary-threshold-min}
	Consider the AOCN $\cA_{\mathrm{bin}}$ depicted in \cref{fig:binary-threshold-min}. Formally, its states are $\{q_a,p,q\}$ with initial state
	$q_a$. The alphabet is $\{a,0,1\}$, and all states are accepting. Its transitions are
	$(q_a,a,\{q_a\},+1)$ and $(x,d,\{p,q\},-d)$ for $x\in\{q_a,p,q\}$ and $d\in\{0,1\}$.

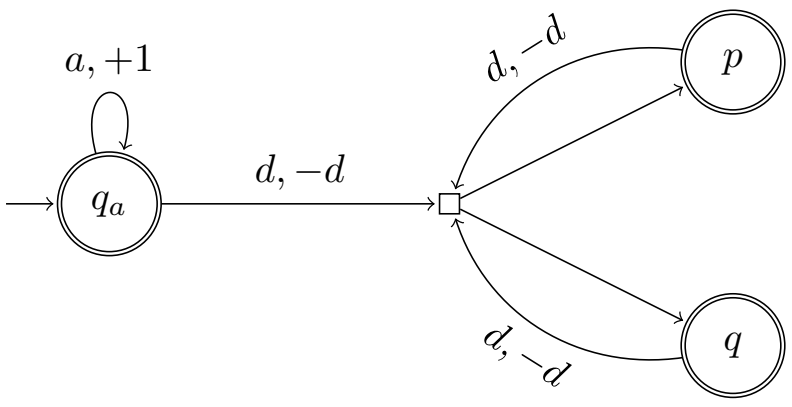
\begin{figure}[ht]
    \centering
		\captionsetup{justification=raggedright}
		\scalebox{0.75}{%
		\begin{tikzpicture}[shorten >=1pt,auto]
			\node[state,initial,accepting,initial text={}] (qa) at (-3,0) {$q_a$};
			\node[draw,rectangle,minimum size=5pt,inner sep=0pt]
			(split) at (0,0) {};
			\node[state,accepting] (p) at (2.5,1.25) {$p$};
			\node[state,accepting] (q) at (2.5,-1.25) {$q$};
			\path[->]
			(qa) edge[loop above] node {$a,+1$} (qa)
			(qa) edge node[above] {$d,-d$} (split)
			(split) edge (p)
			(split) edge (q)
			(p) edge[bend right=40]
			node[above,sloped] {$d,-d$} (split)
			(q) edge[bend left=40]
			node[below,sloped] {$d,-d$} (split);
		\end{tikzpicture}}
		\captionof{figure}{The three-state $\TREE$ gadget for $L_{\mathrm{bin}}$.	Each label $d,-d$ abbreviates the two choices $0,0$ and $1,-1$. All three states are accepting.}
		\label{fig:binary-threshold-min}
\end{figure}
\end{example}

We claim that $\Ltree(\cA_{\mathrm{bin}})=L_{\mathrm{bin}}$. Intuitively, reading $a^n$ accumulates counter $n$ at $q_a$. Each binary letter $d$ costs $d$ and splits the run into two branches, at $p$ and at $q$, each of which must read the remaining suffix. Thus, the counter needed to read $dw$ is $d$ plus twice the counter needed to read $w$, matching the recursive characterization of $\binval{\cdot}$. Hence, from $q_a$ with counter $n$, a binary suffix $w$ can be read if and only if $\binval{w}\leq n$. We formalize this in \cref{app:binary threshold min}, using the requirement vectors defined below.

The \emph{requirement vector} of a word records, for each state, the least counter needed to accept the word from that state under the $\TREE$ semantics. This notion is used throughout the paper, namely in the separation argument of \cref{subsec:min-linear-survival} and in the universality algorithm of \cref{sec: min semantics universality}.
\begin{definition}[Requirement vector]
\label{def:requirement-vector}
\label{def:min-requirement-vector}
\label{def:min-unary-requirement}
Fix an AOCN $\cA=\tup{Q,\Sigma,\cI,\Delta,F}$. For every $w\in\Sigma^*$, define its requirement vector $R(w)=(R_q(w))_{q\in Q}\in\Ninf^Q$ by the following recursion, for $q\in Q$ and $a\in\Sigma$:
$R_q(\varepsilon)=0$ if $q\in F$ and $R_q(\varepsilon)=\infty$ if $q\notin F$, and $R(aw)=\Phi_a(R(w))$,
where, for $a\in\Sigma$, the map $\Phi_a:\Ninf^Q\to\Ninf^Q$ is given by
\[
\Phi_a(x)(q)=\min_{(q,a,S,z)\in\Delta}\max\left\{0,\sum_{p\in S}x(p)-z\right\}.
\]
Here $\Ninf=\nat\cup\{\infty\}$, with $n<\infty$ for every $n\in\nat$, and we use the conventions $\min\emptyset=\infty$, $n+\infty=\infty$, and $\infty-z=\infty$ for finite $n,z$.
\end{definition}

Intuitively, to accept $aw$ from $q$, a run tree takes some transition $(q,a,S,z)$ and must supply each successor $p\in S$ with at least $R_p(w)$. This requires counter $\sum_{p\in S}R_p(w)-z$ at $q$ (or $0$, if this is negative), and $R_q(aw)$ is obtained by choosing the cheapest transition.
Note that each $\Phi_a$ is monotone in the componentwise order, since sums, subtraction of a fixed transition weight, maximum with zero, and minimum over a fixed set of transitions preserve inequalities.
The following lemma confirms the intuition above (see \cref{app:tree suffix requirements}).

\begin{lemma}[Meaning of the requirement vector]
\label{lem:tree-suffix-requirements}
\label{lem:requirement-recurrence}
\label{lem:unary-requirement-meaning}
For every $q\in Q$, $w\in\Sigma^*$, and $v\in\nat$, there is an accepting {run tree} over $w$ from $(q,v)$ if and only if $v\geq R_q(w)$. Consequently, $R_q(w)$ is the least initial counter admitting such a tree, or $\infty$ if no finite counter suffices.
\end{lemma}
\aitodo{Moved the proof of \cref{lem:tree-suffix-requirements} to \cref{app:tree suffix requirements}; original commented out below.}
%

\aitodo{Moved the proof that $\Ltree(\cA_{\mathrm{bin}})=L_{\mathrm{bin}}$ to \cref{app:binary threshold min}; original commented out below.}
%

\subsubsection{Linear suffix requirements under SUM}
We bound the counter needed to accept a suffix under $\SUM$. For an OCN, an accepted word $w$ never needs more than $|\cA||w|$ units of initial counter: this covers the greatest possible cumulative decrement. For AOCNs, we must additionally account for redistribution. The proof trims an accepting allocation backwards, retaining enough counter at each source to supply the required successors.

Fix a $\SUM$ AOCN $\cB$ with state set $Q$, and let $k=|Q|$.
For a configuration $c$, write $\|c\|_1=\sum_{q\in\Act(c)}c(q)$.

\begin{lemma}[Linear SUM requirements]
	\label{lem:linear-sum-requirement}
	Consider a word $w\in\Sigma^*$ that is $\SUM$-accepted from some configuration $c$. 
    Then $w$ is also {$\SUM$-accepted} from some configuration $e\leq c$ that satisfies $\|e\|_1\leq k|\cB||w|$.
\end{lemma}
\aitodo{Moved the proof of \cref{lem:linear-sum-requirement} to \cref{app:linear sum requirement} and replaced it with a proof sketch; original commented out below.}
\begin{proof}[Proof sketch]
We proceed by induction on $|w|$. For $w=\sigma u$, consider the first step $c\sumto{\sigma}c_1$ of an accepting run. By the induction hypothesis, $u$ is accepted from some $e_1\leq c_1$ with $\|e_1\|_1\leq k|\cB||u|$. Since $e_1\leq c_1$, we can trim the allocations of the first step so that each $p\in\Act(c_1)$ receives exactly $e_1(p)$ in total. Each source $q$ then only needs to retain the counter it actually sends, plus at most $|\cB|$ to cover a negative transition weight. This gives a configuration $e\leq c$ from which $w$ is accepted, and since the retained counters sum to $\|e_1\|_1$, we have $\|e\|_1\leq\|e_1\|_1+k|\cB|$. The complete proof is in \cref{app:linear sum requirement}.
\end{proof}

\cref{lem:linear-sum-requirement} gives rise to a natural notion of \emph{capping} configurations at a value that is high enough to guarantee that some suffix can be accepted, as follows.
Consider a configuration $c$ and some $B\in\bbN$. The \emph{capped configuration} $\capB(c)$ is obtained 
by preserving $\Act(c)$ and replacing every active counter $c(q)$ by
$\min\{c(q),B\}$. 

By \cref{lem:linear-sum-requirement}, if a word $w$ of length $m$ is accepted from configuration $c$, then $w$ is also accepted from a configuration whose entries are at most $k|\cB|m$. In particular, capping $c$ at this value guarantees that $w$ is still accepted. By monotonicity, the converse also holds. We therefore have the following.

\begin{corollary}[Capping]
	\label{cor:sum-suffix-capping}
	Let $m\in\bbN$ and define $B=k|\cB|m$. 
    For every configuration $c$ and every word $w$ with $|w|\leq m$, $w$ is $\SUM$-accepted from $c$  if and only if it is $\SUM$-accepted from $\capB(c)$.
\end{corollary}

\subsubsection{$L_{\mathrm{bin}}$ is not $\SUM$-recognizable}
We now show that $L_{\mathrm{bin}}$ is not $\SUM$-recognizable. For a fixed candidate automaton and suffix length $m$, capping leaves only polynomially many configurations. However, the $2^m$ different binary thresholds must yield distinct capped configurations at suitably chosen prefix boundaries: a collision would permit a suffix with a larger threshold after a smaller unary prefix. The following proof makes this contradiction precise.

\begin{theorem}
	\label{thm:min-not-contained-sum}
The language $L_{\mathrm{bin}}$ is recognizable under $\TREE$	semantics, but is not recognizable by any AOCN under $\SUM$ semantics.
\end{theorem}

\begin{proof}
\shtodo{Keep proof.}
Recognizability in $\TREE$ semantics is shown in \cref{exm:binary-threshold-min}.

    Assume by way of contradiction that $\cB$ is an AOCN with $k$ states such that $\Lsum(\cB)=L_{\mathrm{bin}}$.

    Consider some $m\in\bbN$ and let $B=k|\cB|m$.     
    For every $i\in\{0,\ldots,2^m-1\}$, let $w_i\in\{0,1\}^m$ be the unique
	length-$m$ binary word with $\binval{w_i}=i$ (possibly with $0$ padding). 
    We thus have that $a^i w_i\in L_{\mathrm{bin}}$. 
    Consider an accepting run of $\cB$ on $a^i w_i$, and let $c_i$ be the configuration reached after reading $a^i$. 
    In particular $w_i$ is accepted from $c_i$. 
	
	We claim that for every $i\neq j$ we have $\capB(c_i)\neq \capB(c_j)$. That is, all $2^m$ configurations $\capB(c_i)$ are distinct. 
    Indeed, if this were not the case, take $i<j$ with $\capB(c_i)=\capB(c_j)$.
	Since $w_j$ is accepted from $c_j$, then by \cref{cor:sum-suffix-capping} $w_j$ is also accepted from $\capB(c_j)=\capB(c_i)$.
	Since $\capB(c_i)\leq c_i$, then by monotonicity $w_j$ is also accepted from  $c_i$. But then $\cB$ accepts $a^iw_j$, which is a contradiction since $\binval{w_j}=j>i$.
	
	Next, notice that every $B$-capped configuration is an element in $\{0,\ldots,B,\bot\}^k$, so there are at most $(B+2)^k$ $B$-capped configurations. We therefore have
	$2^m\leq(B+2)^k=(k|\cB|m+2)^k$.
	However, the left-hand side is exponential in $m$, whereas the right-hand
	side is polynomial in $m$ with constants depending only on $\cB$. This is a contradiction for sufficiently large $m$, contradicting the existence of $\cB$.
\end{proof}

\subsection{SUM is not contained in TREE}
\label{subsec:min-linear-survival}
We exhibit a $\SUM$-recognizable language that no AOCN recognizes under $\TREE$. More generally, for $f:\bbN\to\bbN$, define
$L_f=\{a^nb^m:n,m\in\bbN,\ m\leq f(n)\}$.
We prove that $\TREE$-recognizability of $L_f$ forces $f(n)\leq C(n+1)$ for some constant $C$. Applying this bound to the quadratic language from \cref{exm: sum-AOCN} gives the desired separation.

\begin{lemma}
    \label{lem:min-two-phase-linear}
Let $f:\bbN\to\bbN$. If there exists an AOCN $\cB$ such that $\Ltree(\cB)=L_f$ then there exists a constant $C_{\cB}\in \bbN$ such that $f(n)\leq C_{\cB}(n+1)$ for every $n\in\bbN$. In particular, if $f\notin O(n)$, then $L_f$ is not recognizable by any AOCN under $\TREE$ semantics.
\end{lemma}

The remainder of this subsection develops the proof of the lemma.
We first establish a linear bound on bounded unary $b$-suffixes, and then apply it to the frontier reached after reading $a^n$. We work directly with accepting {run trees}. When an initial set contains several states, we use one such tree for each initial state, forming a {run forest}.

\subsubsection{Unary requirements and residue thresholds}
Fix an AOCN $\cB=\tup{Q,\Sigma,\cI,\Delta,F}$ and a letter $b\in\Sigma$. Let $k=|Q|$. All {run trees} considered here are over words in $b^*$. We abbreviate the requirement vectors of \cref{def:requirement-vector} by writing $R_q(m)=R_q(b^m)$ and $R(m)=R(b^m)$ for $m\in\nat$, and put $\Phi=\Phi_b$. Thus $R(m+1)=\Phi(R(m))$.
By \cref{lem:tree-suffix-requirements}, an accepting {run tree} over $b^m$ from $(q,v)$ exists exactly when $v\geq R_q(m)$. Although the sequence $R(0),R(1),\ldots$ need not be monotone, monotonicity of $\Phi$ makes it eventually periodically monotone, by a simple well-quasi-order argument (see \cref{app:min common stride}).

\begin{proposition}[Eventual Periodic Monotonicity of $R$]
    \label{prop:min-common-stride}
There exist integers $H\geq0$ and $d\geq1$ such that $R(m)\leq R(m+d)$ for every $m\geq H$.
\end{proposition}
\aitodo{Moved the proof of \cref{prop:min-common-stride} to \cref{app:min common stride}; original commented out below.}
Fix $H$ and $d$ as in \cref{prop:min-common-stride}. Henceforth, we must account for the periodicity of $R$, and therefore most of our notations are parameterized by a residue class modulo $d$.

By \cref{prop:min-common-stride}, for each state $q$ and residue $r\in\{0,\ldots,d-1\}$, the values $R_q(m)$ with $m\geq H$ and $m\equiv r\pmod d$ form a non-decreasing sequence.
\begin{definition}[Residue threshold]
    \label{def:residue-threshold}
For $q\in Q$ and $r\in\{0,\ldots,d-1\}$, define
$\theta_{q,r}=\sup\{R_q(m)\mid m\geq H,\ m\equiv r\pmod d\}\in\bbN_{\infty}$.
We call $(q,v)$ \emph{$r$-sustaining} if $v\geq\theta_{q,r}$, and \emph{$r$-bounded} otherwise.
\end{definition}

Since $v\in\bbN$, an $r$-sustaining pair necessarily has $\theta_{q,r}<\infty$. The threshold is precisely the counter value needed to accept all sufficiently long $b$-suffixes whose lengths have residue $r$, as the following proposition shows (see \cref{app:residue synchronization}).

\begin{proposition}[Meaning of the residue threshold]
    \label{prop:residue-synchronization}
Fix $q\in Q$, $v\in\bbN$, and $r\in\{0,\ldots,d-1\}$.
    \begin{enumerate}
        \item If $(q,v)$ is $r$-sustaining, then for every $m\geq H$ with
$m\equiv r\pmod d$, there is an accepting {run tree} over $b^m$ from $(q,v)$.
        \item If $(q,v)$ is $r$-bounded, then only finitely many integers
$m\equiv r\pmod d$ admit an accepting {run tree} over $b^m$ from $(q,v)$.
    \end{enumerate}
\end{proposition}
\aitodo{Moved the proof of \cref{prop:residue-synchronization} to \cref{app:residue synchronization}; original commented out below.}

We now wish to reason about consecutive steps in a run on $b^m$. Intuitively, we make the simple but crucial observation that if $(q,v)$ is $r$-bounded, then at least one of its successors is also bounded (for the appropriate residue). Note that after reading a single $b$, we are left with reading $b^{m-1}$, leading to the following notation: for a residue $r$, write $r^-=(r-1)\bmod d$. Indeed, if all children of $(q,v)$ were $r^-$-sustaining, attaching their accepting run trees would yield accepting run trees from $(q,v)$ over all sufficiently long $b^m$ with $m\equiv r\pmod d$ (see \cref{app:bounded parent bounded child}).
\begin{proposition}[A bounded parent has a bounded child]
    \label{prop:bounded-parent-bounded-child}
Let $(q,v)$ be $r$-bounded. Consider a $b$ step in a run on $b^m$ that uses a transition $(q,b,S,z)\in\Delta$ and a distribution $e:S\to\bbN$ satisfying $\sum_{p\in S}e(p)=v+z$. Then some child $(p,e(p))$ of $(q,v)$, with $p\in S$, is $r^-$-bounded.
\end{proposition}
\aitodo{Moved the proof of \cref{prop:bounded-parent-bounded-child} to \cref{app:bounded parent bounded child}; original commented out below.}

\subsubsection{Linear survival of bounded pairs}
We now {turn to showing} that if $b^m$ is accepted from a bounded pair $(q,v)$, then $m$ is linear in $v$. We start with some definitions. Let
$\Theta=\max(\{0\}\cup\{\theta_{q,r}\mid q\in Q,\ 0\leq r<d,\ \theta_{q,r}<\infty\})$
be an upper bound on all the finite $\theta_{q,r}$. Recall that $k=|Q|$ is the number of states in $\cB$, and $|\cB|$ is the maximal absolute value of a weight in $\cB$. We set $W_e=|\cB|+k\Theta$ and $M=kd$.

\begin{figure}[t]
		\centering
		\scalebox{0.9}{%
		\begin{tikzpicture}[>=stealth,font=\scriptsize,vertex/.style={circle,fill,inner sep=1.3pt},context/.style={vertex,fill=gray!55},every label/.style={font=\scriptsize},label distance=1pt]
			\node[vertex,label=left:$\tup{q,0}$] (q0) at (0,.85) {};
			\node[context,label=left:$\tup{p,0}$] (p0) at (0,1.4) {};
			\node[context,label=left:$\tup{s,0}$] (s0) at (0,1.95) {};
			\node[context,label=below:$\tup{q,1}$] (q1) at (-.85,0) {};
			\node[context,label=below:$\tup{p,1}$] (p1) at (-1.65,0) {};
			\node[context,label=below:$\tup{s,1}$] (s1) at (-2.45,0) {};
			\node[context,label=right:$\tup{q,2}$] (q2) at (0,-.85) {};
			\node[context,label=right:$\tup{p,2}$] (p2) at (0,-1.4) {};
			\node[context,label=right:$\tup{s,2}$] (s2) at (0,-1.95) {};
			\node[context,label=below:$\tup{q,3}$] (q3) at (.85,0) {};
			\node[vertex,label=below:$\tup{p,3}$] (p3) at (1.65,0) {};
			\node[vertex,label=below:$\tup{s,3}$] (s3) at (2.45,0) {};
			\draw[->,semithick] (q0) to[out=0,in=90] node[pos=.65,above right] {$0$} (p3);
			\draw[->,semithick] (q0) to[out=40,in=90] node[pos=.65,above right] {$-2$} (s3);
			\node[align=left] at (-4,1.5) {$d=4$\\$(q,b,\{p,s\},+2)$\\$\theta_{p,3}=4,\ \theta_{s,3}=2$};
		\end{tikzpicture}}

	\captionsetup{justification=raggedright}
	\caption{A schematic {partial leftover graph} for $d=4$. The transition $(q,b,\{p,s\},+2)$ is shown only at residue $r=0$, whose successor residue is $3$. Assuming $\theta_{p,3}=4$ and $\theta_{s,3}=2$, the edge to $\tup{p,3}$ has weight $2-\theta_{s,3}=0$, while the edge to $\tup{s,3}$ has weight $2-\theta_{p,3}=-2$. The other vertices indicate the residue layers; all other edges are omitted.}
	\label{fig:residue graph}
\end{figure}
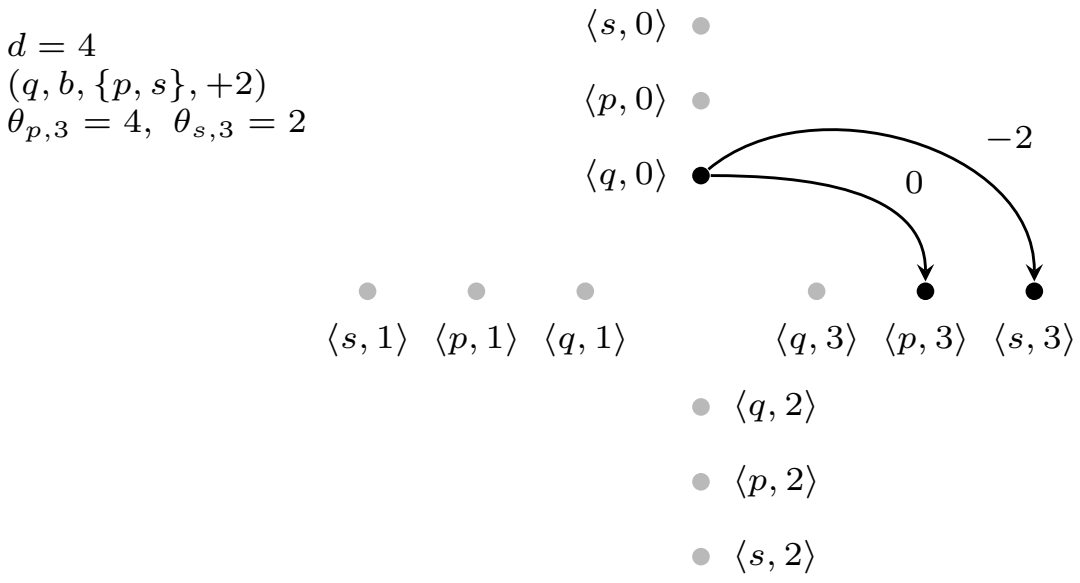

Intuitively, when a state $q$ gathers at least $W_e$ counter value, it can ``afford'' to cover the thresholds $\theta_{p,r}$ for all of its children, if they are finite. We can then ask how much counter is left over for some distinguished child. This is captured by the following definition (see \cref{fig:residue graph}).

\begin{definition}[Leftover graph]
    \label{def:effective-graph}
The \emph{leftover graph} $G_+$ is a weighted directed multigraph whose vertices are $Q\times\{0,\ldots,d-1\}$. There is an edge $\tup{q,r}\xrightarrow{\zeta}\tup{p,r^-}$ (with weight $\zeta$) if there exists a transition $(q,b,S,z)\in\Delta$ with $p\in S$ such that $\theta_{p',r^-}<\infty$ for every $p'\in S\setminus\{p\}$ and
    \begin{equation}
        \label{eq:min-effective-weight}
        \zeta=z-\sum_{p'\in S\setminus\{p\}}\theta_{p',r^-}.
    \end{equation}
\end{definition}

The weight $\zeta$ is the signed change in the distinguished child's counter after assigning each sibling its finite threshold. Starting with counter $x$, the resulting counter is $x+\zeta$ when this allocation is feasible. The residue component of a vertex in $G_+$ records a remaining-length residue, not a counter value; we write $\tup{q,r}$ to distinguish it from a pair $(q,v)$.

Observe that there are at most $k-1$ other children, so we always have $|\zeta|\leq W_e$. Individual edge weights may be positive. The following lemma establishes negativity only for cycles satisfying its boundedness and counter hypotheses.

\begin{remark}
    \label{rmk:leftover graph all bounded}
    An edge associated with a transition can exist only if at most one successor has infinite threshold for the successor residue. If two or more successors have infinite thresholds, no choice of distinguished child produces an edge.
    
	In the proof of \cref{lem:linear-min-survival}, such transitions are handled by following a bounded child with minimum counter; its allocation is at most half the updated parent counter.
\end{remark}

The key structural result of the leftover graph is that it does not contain non-negative cycles on bounded pairs, under certain conditions.
Intuitively, if such a cycle existed, a run could traverse it repeatedly along a distinguished branch, giving each side child exactly its threshold, without losing counter on the distinguished branch. This would allow $(q,v)$ to accept $b^m$ for infinitely many $m$ of residue $r$, contradicting its boundedness (see \cref{app:no nonnegative effective cycle}).
\aitodo{Added a short outline of the proof of \cref{lem:no-nonnegative-effective-cycle}.}

\begin{lemma}[{No non-negative leftover cycle}]
    \label{lem:no-nonnegative-effective-cycle}
Let $(q,v)$ be $r$-bounded, with $v\geq MW_e$. Suppose there is an accepting {run tree} over $b^m$ from $(q,v)$ with $m\geq H$ and $m\equiv r\pmod d$. Then every simple cycle of $G_+$ based at $\tup{q,r}$ has weight at most $-1$.
\end{lemma}
\aitodo{Moved the proof of \cref{lem:no-nonnegative-effective-cycle} to \cref{app:no nonnegative effective cycle}; original commented out below.}
%
%
%

We are now ready for our main technical result, showing that from a bounded pair $(q,v)$ we can accept $b^m$ only for $m$ at most linear in $v$. The reasoning here is based both on \cref{lem:no-nonnegative-effective-cycle} and on the remaining case mentioned in \cref{rmk:leftover graph all bounded}. The complete proof can be found in \cref{apx:lem:linear-min-survival}.

\begin{lemma}[Linear residue survival]
    \label{lem:linear-min-survival}
There exists a constant $C=C(\cB)$ such that, for every $q\in Q$, $v,m\in\bbN$, and $r\in\{0,\ldots,d-1\}$, if $m\equiv r\pmod d$, $(q,v)$ is $r$-bounded, and there is an accepting {run tree} over $b^m$ from $(q,v)$, then $m\leq C(v+1)$.
\end{lemma}
\begin{proof}[Proof Sketch]
Set $D=MW_e+|\cB|$ and $V=\max\{1,\Theta,MW_e,3D\}$. There are finitely many triples $(p,s,x)$ with $p\in Q$, $0\leq s<d$, $0\leq x\leq V$, and $(p,x)$ $s$-bounded. By \cref{prop:residue-synchronization}, each triplet admits only finitely many accepted lengths congruent to $s$ modulo $d$. Choose an integer $K\geq H$ bounding all these lengths. Consequently, if $(p,x)$ is $s$-bounded, $x\leq V$, and $b^h$ is accepted with $h\equiv s\pmod d$, then $h\leq K$.

Let $(q,v)$ be $r$-bounded as in the premise of the lemma, and fix an accepting {run tree} over $b^m$ from $(q,v)$. We track a specific branch of the run (from $(q,v)$, but not necessarily to the end of the run) as follows. At each chosen node $(p,x)$ along the run, let $h$ be the remaining length of the suffix to be read, and denote $s=h\bmod d$. By \cref{prop:bounded-parent-bounded-child}, since $(q,v)$ is $r$-bounded, there is always a child that is bounded (for its respective residue). We can therefore  track a branch with the invariant that $(p,x)$ is $s$-bounded. Among such branches, we choose one by the following procedure.

     \begin{description}
        \item[Termination:] We stop the branch if $x\leq V$ or $h\leq K$. 
		Observe that in either case the remaining depth is at most $K$: if $h\le K$ this is by definition, and if $x\le V$ then the choice of $K$ guarantees we cannot accept the remaining suffix $b^h$ with $h>K$.

        Otherwise, let $(p,b,S,z)$ and $e:S\to\bbN$ be the transition and distribution at the current node, and let
$\Bnd=\{p'\in S\mid (p',e(p'))\text{ is }s^-\text{-bounded}\}$.
Note that $\Bnd\neq \emptyset$ by \cref{prop:bounded-parent-bounded-child}.

If some $p'\in\Bnd$ has finite threshold, then $e(p')<\theta_{p',s^-}\leq\Theta\leq V$ (otherwise $(p',e(p'))$ is not bounded, as per \cref{def:residue-threshold}). We then follow this child, and we terminate by reaching the former condition, again with remaining suffix of length at most $K$.

We henceforth assume every child in $\Bnd$ has infinite threshold, and we distinguish two cases.
        \item[Halving step: ]If $|\Bnd|\geq 2$, track a child $p^*\in\Bnd$ of minimum counter value. 
Since $\sum_{p'\in\Bnd}e(p')\leq x+z\leq x+|\cB|$, its counter $x'=e(p^*)$ satisfies
        \begin{equation}
            \label{eq:min-halving-step}
            x'\leq\frac{x+|\cB|}{2}.
        \end{equation}

        \item[Singleton step:]
If $\Bnd=\{p^*\}$ we follow $p^*$. Note that now, every other child is $s^-$-sustaining, so $e(p')\geq\theta_{p',s^-}$ for $p'\in S\setminus\{p^*\}$. Thus, the leftover graph $G_+$ (\cref{def:effective-graph}) contains the edge $\tup{p,s}\xrightarrow{\zeta}\tup{p^*,s^-}$ defined by \cref{eq:min-effective-weight}, and
    \begin{equation}
        \label{eq:min-effective-step}
        e(p^*)=x+z-\sum_{p'\in S\setminus\{p^*\}}e(p')\leq x+\zeta.
    \end{equation}

{Here $x+\zeta$} is the largest counter that can be assigned to $p^*$ after reserving the siblings' thresholds.

    \end{description}
We track a path in the run according to this procedure, and along the path mark which steps are Halving steps and which are Singleton steps. We split the path to segements of consecutive singleton steps, as depicted in \cref{fig:singleton-block-decomposition}.
 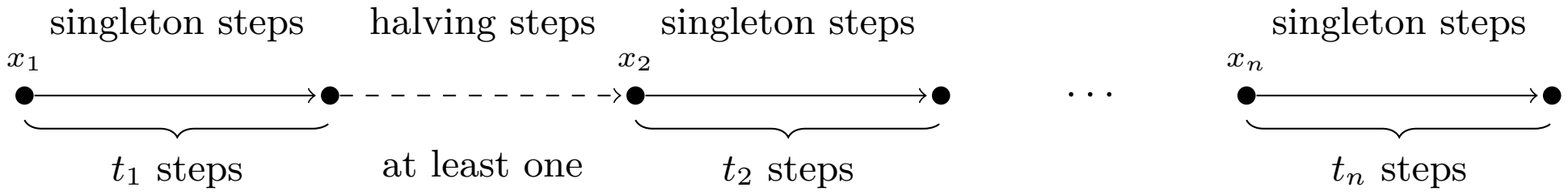
\begin{figure}[htbp]
    \centering
    \begin{tikzpicture}[shorten >=1pt,
     dot/.style={circle,fill,inner sep=1.5pt},
     lab/.style={font=\small,align=center}]
     \node[dot,label=above:$x_1$] (x1) at (0,0) {};
     \node[dot] (y1) at (2.5,0) {};
     \node[dot,label=above:$x_2$] (x2) at (5,0) {};
     \node[dot] (y2) at (7.5,0) {};
     \node[dot,label=above:$x_n$] (xn) at (10,0) {};
     \node[dot] (yn) at (12.5,0) {};
     \draw[->] (x1) -- node[lab,above=9pt] {singleton steps} (y1);
     \draw[->,dashed] (y1) -- node[lab,above=9pt] {halving steps}
       node[lab,below=9pt] {at least one} (x2);
     \draw[->] (x2) -- node[lab,above=9pt] {singleton steps} (y2);
     \node at (8.75,0) {$\cdots$};
     \draw[->] (xn) -- node[lab,above=9pt] {singleton steps} (yn);
     \foreach \a/\b/\j in {0/2.5/1,5/7.5/2,10/12.5/n} {
      \draw[decorate,decoration={brace,mirror,amplitude=4pt}]
        (\a,-.2) -- node[lab,below=5pt] {$t_{\j}$ steps} (\b,-.2);
     }
    \end{tikzpicture}
\caption{Decomposition of the tracked non-terminating prefix into maximal singleton blocks. Block $j$ starts with counter $x_j$ and contains $t_j$ steps. Successive singleton blocks are separated by at least one halving step. Initial and final halving sequences, the optional terminating step, and the remaining suffix are omitted. The display is schematic for several blocks.}
    \label{fig:singleton-block-decomposition}
\end{figure}

We turn to reason about the length of this path, and show that it is linearly bounded.
This is done in two phases. First, we bound the maximal length of a block of $t\geq 1$ consecutive singleton steps, beginning with counter $x$. 
Intuitively, this is done by observing that a cycle within a singleton-step block corresponds to a cycle in the $G_+$, and therefore has a negative effect on the counter by \cref{lem:no-nonnegative-effective-cycle}. We can thus show that such blocks must be linear in $x$, and in particular -- cannot \emph{increase} the counter too much, if at all.

In the second phase, we examine the halving steps. We notice that there, the minimal child selected receives at most half of the updated counter value (\cref{eq:min-halving-step}). Intuitively, this means there are at most logarithmically many such steps, leading to an overall path length of $O(n\log n)$, which would suffice for our proof.
However, this is not quite precise, since the counter may increase somewhat between halving steps. 
Nonetheless, with some careful accounting, we are able to show that the path length is overall linear in the initial counter.

\end{proof}

\subsubsection{From unary survival to the separation}
We apply \cref{lem:linear-min-survival} to the labelled nodes on the {run forest} frontier after $a^n$. At least one node must be bounded for the residue of the longest accepted $b$-suffix; otherwise all frontier nodes could accept a longer suffix of that residue. Since every frontier counter is at most $|\cB|n$, \cref{lem:linear-min-survival} bounds $f(n)$ linearly in $n$ (see \cref{app:min two phase linear} for the complete proof of \cref{lem:min-two-phase-linear}).
\aitodo{Added a sentence to the explanation of how \cref{lem:min-two-phase-linear} follows; its proof is now in the appendix.}

\aitodo{Moved the proof of \cref{lem:min-two-phase-linear} to \cref{app:min two phase linear}; original commented out below.}

{Recall from \cref{exm: sum-AOCN} that} the language $\Set{a^n b^m}{n,m\in\bbN,\ m\leq \frac{n(n+1)} 2}$ is recognizable under $\SUM$ semantics. Since $\frac{n(n+1)} 2\notin O(n)$, \cref{lem:min-two-phase-linear} shows that it is not recognizable under $\TREE$ semantics. We therefore obtain the desired separation.

\begin{corollary}[SUM is not contained in TREE]
    \label{cor:sum-not-contained-min}
There exists an AOCN whose language under $\SUM$ semantics is not recognizable by any AOCN under $\TREE$ semantics.
\end{corollary}

\section{Decision Problems for AOCNs}
\label{sec:decision-problems}
We study emptiness, asking whether $\Lsem(\cA)=\emptyset$, and universality, asking whether $\Lsem(\cA)=\Sigma^*$. Numerical inputs are binary-encoded; the lower bounds already hold for unary encodings. Full algorithms, proofs, and complexity conventions appear in \cref{app:decision-problems}.


\subsection{The Emptiness Problem}
\label{sec:emptiness}
Despite the fact that AOCNs are not closed under complementation, their emptiness problem still becomes as hard as universality for OCNs.
\begin{theorem}
\label{thm:emptiness-complete}
\label{cor:emptiness is ackermann complete}
The emptiness problem for AOCNs is Ackermann-complete under both the SUM and the MIN semantics.
\end{theorem}
The upper bound follows from well-quasi-order arguments. Specifically, monotonicity makes the configurations from which acceptance is reachable upward-closed. We represent this set by its finite minimal basis, starting with the minimal accepting configurations and repeatedly adding minimal predecessors. The configuration w.q.o. ensures stabilization, and we use the control-functions framework to obtain Ackermannian complexity. Nonemptiness then amounts to checking whether an initial configuration covers a basis element (\cref{app:decision-emptiness}).

\subsubsection{Ackermann-hardness of the emptiness problem}
\label{sec:ack hardness emptiness}
We proceed with a lower bound matching the upper bound of \cref{thm:emptiness in ackermann}. 
We show a reduction from the coverability problem for \emph{Reset Petri Nets}, which is Ackermann-hard~\cite{schnoebelen2010revisiting}. The full details can be found in \cref{apx:ack hardness emptiness}.

A \emph{Reset Petri Net} is a petri net $\mathcal N=\langle P,T\rangle$,
	where each transition $t\in T$ is associated with a set $R_t\subseteq P$ of \emph{reset places}.
    Intuitively, when $t$ fires, it consumes $\mathrm{cost}_t(p)$ from certain locations $p$, produces $\mathrm{gain}_t(p)$ to other locations $p$, and resets the number of tokens in $R_t$ to $0$. 
	
The \emph{coverability problem} asks, given $\mathcal N$ and markings
	$M_0,M_f$, whether some reachable marking $M$ satisfies $M_f\leq M$,
	where the order is componentwise. This problem is Ackermann-hard~\cite{schnoebelen2010revisiting}.

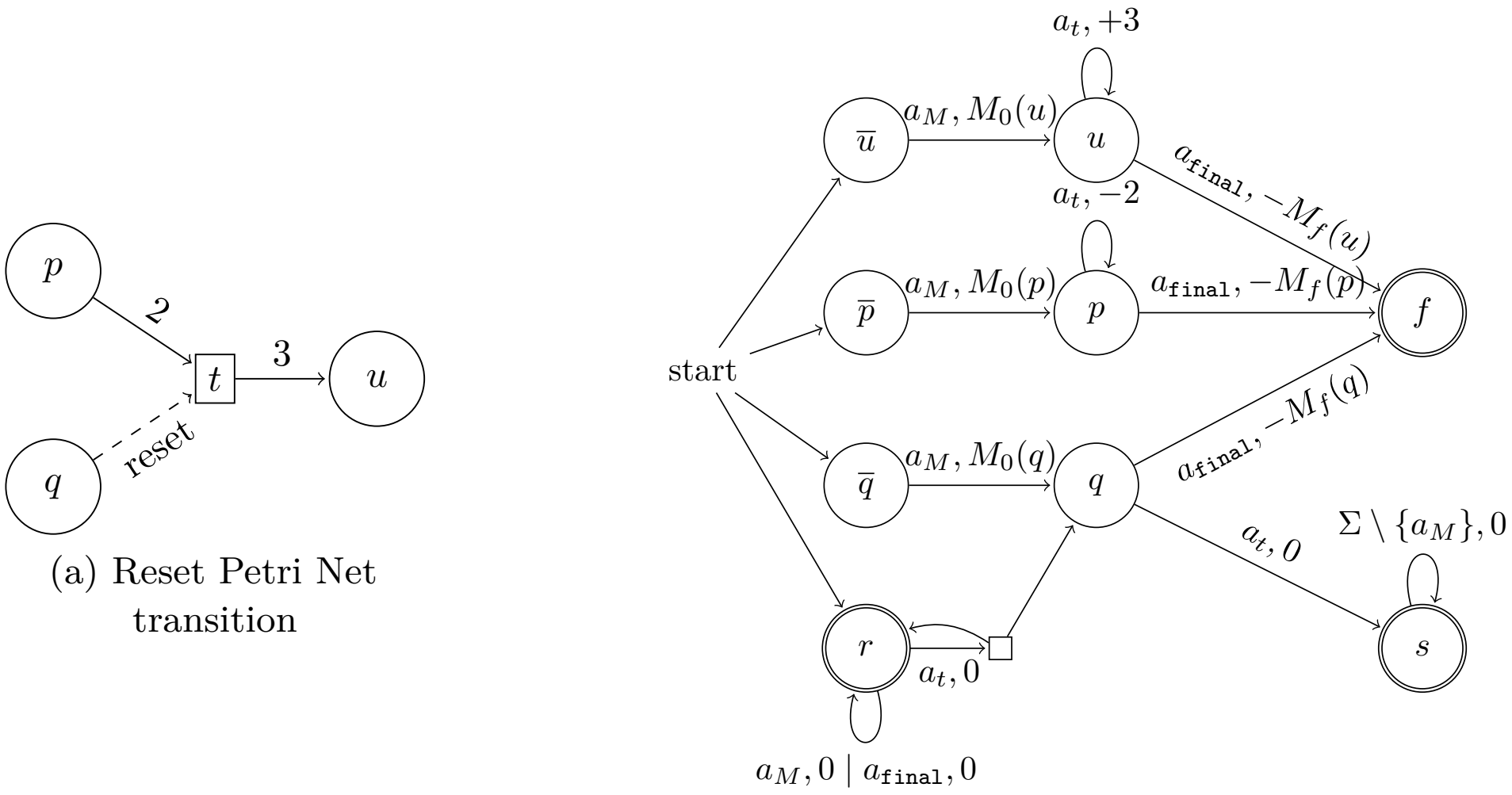
\begin{figure}[ht]
	\centering
	\begin{minipage}{0.27\textwidth}
		\centering
		\scalebox{0.9}{%
		\begin{tikzpicture}[shorten >=1pt,node distance=3cm,on grid,auto]
			\node at (0,1) [state] (p) {$p$};
			\node at (0,-1) [state] (q) {$q$};
			\node at (1.5,0) [draw,rectangle] (t) {$t$};
			\node at (3,0) [state] (u) {$u$};
			
			\path[every node/.style={sloped,anchor=south,auto=false}, ->]
			(p) edge node {$2$} (t)
			(q) edge [dashed] node [below] {reset} (t)
			(t) edge node {$3$} (u)
			;
		\end{tikzpicture}}

		\small (a) Reset Petri Net transition
	\end{minipage}
	\hfill
	\begin{minipage}{0.69\textwidth}
		\centering
		\scalebox{0.8}{%
		\begin{tikzpicture}[shorten >=1pt,node distance=3cm,on grid,auto]
			\node at (-1.7,-0.2) (start) {start};
			
			\node at (0,2.2) [state] (ub) {$\overline u$};
			\node at (0,0.4) [state] (pb) {$\overline p$};
			\node at (0,-1.4) [state] (qb) {$\overline q$};
			\node at (0,-3.1) [state,accepting] (r) {$r$};
			
			\node at (2.4,2.2) [state] (u) {$u$};
			\node at (2.4,0.4) [state] (p) {$p$};
			\node at (2.4,-1.4) [state] (q) {$q$};
			
			\node at (1.4,-3.1) [draw,rectangle] (ur) {};
			
			\node at (5.8,-3.1) [state,accepting] (s) {$s$};
			\node at (5.8,0.4) [state,accepting] (f) {$f$};
			
			\draw[->] (start) -- (ub);
			\draw[->] (start) -- (pb);
			\draw[->] (start) -- (qb);
			\draw[->] (start) -- (r);
			
			\path[every node/.style={sloped,anchor=south,auto=false}, ->]
			(ub) edge node {$a_M,M_0(u)$} (u)
			(pb) edge node {$a_M,M_0(p)$} (p)
			(qb) edge node {$a_M,M_0(q)$} (q)
			
			(u) edge [loop above] node {$a_t,+3$} ()
			(p) edge [loop above] node {$a_t,-2$} ()
			(q) edge node [above] {$a_t,0$} (s)
			
			(r) edge node [below] {$a_t,0$} (ur)
			(ur) edge [bend right=25] (r)
			(ur) edge (q)
			
			(u) edge node {$a_{\mathtt{final}},-M_f(u)$} (f)
			(p) edge node {$a_{\mathtt{final}},-M_f(p)$} (f)
			(q) edge node [below] {$a_{\mathtt{final}},-M_f(q)$} (f)
			;
			
			\draw[->]
			(r) edge[loop below]
			node[below] {$a_M,0 \mid a_{\mathtt{final}},0$} ();
			
			\draw[->]
			(s) edge[loop above]
			node[above] {$\Sigma\setminus\{a_M\},0$} ();
		\end{tikzpicture}}

		\small (b) Corresponding AOCN
	\end{minipage}
	
	\caption{A Reset Petri Net transition and its AOCN simulation.
		The transition consumes two tokens from $p$, resets $q$, and produces
		three tokens in $u$. In the simulating AOCN, the states $\overline u,\overline p,\overline q$ initialize the marking, $r$ supplies zero-valued copies of reset places, $s$ collects
		discarded values, and $f$ is used for the final coverability test. The sink has no $a_M$-transition.}
	\label{fig:reset-net-gadget}
\end{figure}

\begin{theorem} \label{thm:emptiness ackermann hard}
	The emptiness problem for AOCNs is Ackermann-hard under both the SUM
	and the MIN semantics.
\end{theorem}
\begin{proof}[Proof Sketch]
We reduce from coverability with initial marking $M_0$ and target marking $M_f$, to AOCN non-emptiness.
	
Intuitively, we construct an AOCN $\cA$ whose states include the places $P$, and additional fresh states $r,s$. The alphabet of $\cA$ is essentially the transitions in $T$. 
	After an initialization phase (involving an additional copy of $P$, denoted e.g., $\overline{p}$ in \cref{fig:reset-net-gadget}), we ensure that each state $p$ has counter value $M_0(p)$. Then, upon reading a transition $t\in T$ with update $v_t$ and reset $R_t$, the AOCN $\cA$ simulates the Petri Net as follows:
	\begin{itemize}
		\item Each state $p\notin R_t$ has its counter updated by $v_t(p)$. 
		\item Each state $p\in R_t$ moves all its counter to $s$, and receives counter $0$ from $r$.
	\end{itemize}
	The crux of the construction (and indeed, the only place where alternation is used) is to ensure that $r$ remains active and with counter $0$, so we can use it to reset states. This can be easily achieved in both the $\MIN$ and $\SUM$ semantics, since their split of $0$ counter is identical.
	
    Finally, a special ending symbol ensures that each state $p\in P$ has counter value at least $M_f(p)$, thus ensuring coverability. 
\end{proof}

\subsection{The Universality Problem}
\label{sec:universality sum}
\label{sec: min semantics universality}
The direct approach explores \emph{macro-states}: finite sets of maximal configurations reachable after a prefix. Smaller configurations can be discarded by monotonicity. Exploration stops at a macro-state if a previously explored one is below it in the \emph{majoring order}: each configuration of the earlier set is dominated by one in the current set. Any suffix rejected from the current set is then also rejected from the earlier one. The well-quasi-order on these sets ensures termination, but its controlled bad-sequence bounds give Hyper-Ackermannian time (\cref{app:decision-sum-universality}).
\begin{theorem}
\label{thm:universality-decidability}
Universality for AOCNs under $\SUM$ semantics is decidable in Hyper-Ackermannian, i.e. $\mathbf F_{\omega^\omega}$, time.
\end{theorem}

Under $\MIN$, the requirement vector $R(w)$ from \cref{def:requirement-vector} records the least counter needed at each state to accept $w$. A word is rejected exactly when every initial support contains a state with positive requirement. These vectors form an upward-closed target set. We work backwards from this set under the maps $\Phi_a$, maintaining finite minimal bases, and test whether the resulting closure contains $R(\varepsilon)$. Crucially, basis vectors remain finite and their coordinates grow only linearly per round. Controlled bad sequences in $\nat^Q$ therefore give Ackermannian time (\cref{app:decision-min-universality}).

OCN trace universality supplies an Ackermannian lower bound for both semantics~\cite{Hofman2018}: make every state accepting. Thus we obtain the following; the exact complexity for $\SUM$ remains open.
\begin{corollary}
\label{cor:min-universality-complete}
The universality problem for AOCNs under MIN semantics is Ackermann-complete.
\end{corollary}

\bibliography{ref}
\newpage
\appendix 

\section{Proofs}
\label{apx:proofs}

\subsection{Proof of \cref{thm: tree=min}}
\label{app:tree=min}
First observe that acceptance by a run tree is monotone in its initial
counter: if a tree accepts $w$ from $(q,v)$, then one accepts $w$ from
$(q,v+e)$ for every $e\in\bbN$. Keep the same transitions and pass the
extra $e$ units to one child at each affected node, continuing down to a
leaf. This is possible because successor sets are nonempty. It preserves
all state labels and makes no counter smaller.

We prove a stronger statement by induction on $|w|$: a configuration $c$
admits an accepting $\MIN$ run over $w$ if and only if, for every
$q\in\Act(c)$, there is an accepting run tree over $w$ from $(q,c(q))$.
For $w=\varepsilon$, both conditions say precisely $\Act(c)\subseteq F$.

Suppose the statement holds for $u$, and let $w=au$.
If an accepting $\MIN$ run starts with $c\minto{a}c'$, fix the transitions
$(q,a,S_q,z_q)$ and distributions $d_q$ witnessing this step.
By induction, each $p\in\Act(c')$ has an accepting tree over $u$ from
$(p,c'(p))$. For every $q\in\Act(c)$ and $p\in S_q$, the $\MIN$ rule gives
$d_q(p)\geq c'(p)$. Tree monotonicity therefore supplies an accepting tree
from $(p,d_q(p))$. Attach these trees to a root labelled $(q,c(q))$ using
its chosen transition and distribution. This gives the required accepting
tree over $au$ for every active $q$.

Conversely, choose an accepting tree over $au$ from $(q,c(q))$ for every
$q\in\Act(c)$. Their root transitions and allocations form an
$a$-distribution from $c$: for each active $q$, keep its root allocation
on $S_q$.
Let $c'$ be the induced $\MIN$ configuration. For every
active successor $p$, the minimum defining $c'(p)$ is attained by one
of the incoming allocations. The corresponding child in the selected
trees has label $(p,c'(p))$ and an accepting subtree over $u$.
The induction hypothesis now supplies an accepting $\MIN$ run from $c'$
over $u$. Prepending $c\minto{a}c'$ proves this direction.
If $\Act(c)=\emptyset$, the distribution is empty, $c'$ also has empty
support, and the same argument holds with no trees to choose.

Finally, apply this statement to each initial configuration $c_I$.
Its active states are exactly $I$, all with counter zero, so the trees
in the statement form exactly an accepting run forest from $I$.
Existentially choosing $I\in\cI$ proves the language equality, including
the cases of an empty initial family or an empty initial set.
\hfill\qed

\subsection{Proof of \cref{thm:AOCNs closed under union and intersection}}
\label{app:closure union intersection}
    Assume without loss of generality that
    $Q_\cA\cap Q_\cB=\emptyset$.

    For the union, let
    $\cC=\tup{Q_\cA\cup Q_\cB,\Sigma,\cI_\cA\cup\cI_\cB,\Delta_\cA\cup\Delta_\cB,F_\cA\cup F_\cB}$.
    Choosing an initial set of $\cC$ amounts to choosing an initial set of
    either $\cA$ or $\cB$, after which the run remains entirely within the
    chosen component. Hence $\Lsem(\cC)=\Lsem(\cA)\cup\Lsem(\cB)$.

    For the intersection, let
    $\cI_\cD=\{I_\cA\cup I_\cB\mid I_\cA\in\cI_\cA,\ I_\cB\in\cI_\cB\}$
    and define
    $\cD=\tup{Q_\cA\cup Q_\cB,\Sigma,\cI_\cD,\Delta_\cA\cup\Delta_\cB,F_\cA\cup F_\cB}$.
    Every initial configuration of $\cD$ simultaneously induces an initial
    configuration of $\cA$ and an initial configuration of $\cB$. Since the
    two state spaces are disjoint and no transition connects the two
    components, their runs evolve independently under either semantics.
    The final configuration of $\cD$ is accepting exactly when the final
    configurations of both components are accepting. Therefore,
    $\Lsem(\cD)=\Lsem(\cA)\cap\Lsem(\cB)$.
\hfill\qed

\subsection{Proof of \cref{lem:monotonicity}}
\label{app:monotonicity}
Fix transitions $(q,a,S_q,z_q)$ and allocations $d_q:S_q\to\nat$
witnessing the step from $c$. For each $q\in\Act(c)$, choose one
$p_q\in S_q$ and add $\hat c(q)-c(q)$ to $d_q(p_q)$, leaving the other
allocations unchanged. Their sum is now $\hat c(q)+z_q$, so they witness
a valid step from $\hat c$. The successor support is unchanged, and every
incoming contribution is at least its original value. Both their sum and
their minimum can therefore only increase. This gives $c'\leq\hat c'$.
\hfill\qed

\subsection{Proof of \cref{lem:not-geq-language}}
\label{app:not geq language}
    Assume by way of contradiction {that $\cA$ is an AOCN such that} 
    $\Lsem(\cA)=\{a^n b^m\mid n\leq m\}$ for some $\sem\in \{\mathrm{SUM},\mathrm{MIN}\}$. 
    Let $N=\chi(\cA,0)$, and consider an accepting run
    $c_0,c_1,\ldots,c_{2N}$ of $\cA$ on $a^N b^N$.
    Since $c_0$ is an initial configuration, $\|c_0\|_\infty=0$.
    Applying \cref{lem: longest-antichain} to the prefix
    $c_0,\ldots,c_N$ over $a^N$, there exist $0\leq i<j\leq N$ such that $c_i\leq c_j$.
    By \cref{cor:run monotonicity}, the accepting suffix run
    starting at $c_i$ over $a^{N-i}b^N$ can be simulated from $c_j$.
    Its final support is preserved, so the new suffix run is accepting.
    Thus, there is an accepting run of $\cA$ on the word $a^j\cdot a^{N-i}b^N=a^{N+j-i}b^N$. Since $j>i$, then $N+j-i>N$, contradicting the assumed language of $\cA$.
    We conclude that $\Lsem(\cA) \neq \{a^n b^m\mid n\leq m\}$.
\hfill\qed

\subsection{Proof of \cref{exm:binary-threshold-min}}
\label{app:binary threshold min}
We apply \cref{def:requirement-vector} to $\cA_{\mathrm{bin}}$. We prove simultaneously for all $x\in\{q_a,p,q\}$ that $R_x(w)=\binval{w}$, by induction on $|w|$. For $w=\varepsilon$, all states are accepting, so $R_x(\varepsilon)=0=\binval{\varepsilon}$. For the induction step, assume $R_x(w)=\binval{w}$ for all three states, and let $d\in\{0,1\}$. The $d$-transition from each state has weight $-d$ and successor set $\{p,q\}$, so the recursive definition gives
$R_x(dw)=\max\{0,d+R_p(w)+R_q(w)\}=d+2\binval{w}=\binval{dw}$.
This establishes the claim for every binary word and all three states.

After reading $a^n$, the automaton is at $q_a$ with counter $n$. By \cref{lem:tree-suffix-requirements}, it accepts the suffix $w$ exactly when $n\geq\binval{w}$. Once a binary letter is read, only $p$ and $q$ occur, and neither has an $a$-transition. Thus no word outside $a^*\{0,1\}^*$ is accepted, proving that $\Ltree(\cA_{\mathrm{bin}})=L_{\mathrm{bin}}$.
\hfill\qed

\subsection{Proof of \cref{lem:tree-suffix-requirements}}
\label{app:tree suffix requirements}
We argue by induction on $|w|$. For $w=\varepsilon$, the one-node tree is accepting exactly when $q\in F$, as specified by $R_q(\varepsilon)$.

For $w=au$, fix a transition $(q,a,S,z)$. By induction, its children admit accepting trees over $u$ exactly when their allocated counters are at least $R_p(u)$ for every $p\in S$. Such an allocation exists precisely when $v+z\geq\sum_{p\in S}R_p(u)$.
Indeed, necessity follows by summing the allocations. Conversely, the inequality makes all child requirements finite; assign each child its requirement and distribute any surplus to one child, using $S\neq\emptyset$. Attaching the accepting child trees completes the {run tree}. Since $v\geq0$, the inequality is equivalent to $v\geq\max\{0,\sum_{p\in S}R_p(u)-z\}$. Taking the minimum over the available transitions proves the claim, including the case where no transition has finite requirements.
\hfill\qed

\subsection{Proof of \cref{lem:linear-sum-requirement}}
\label{app:linear sum requirement}
    We prove the lemma by induction on $|w|$. 
    For $w=\varepsilon$, the active states of $c$ are accepting (since $\varepsilon$ is accepted from $c$). Thus, $\varepsilon$ is also accepted from the configuration $e$ where $e(q)=0$ for $q\in \Act(c)$ and $e(q)=\bot$ otherwise, and $\|e\|_1=0\le k|\cB||\varepsilon|$.
    For the induction step, let $w=\sigma u$, and consider the first step
	$c\sumto{\sigma}c_1$ of an accepting run on $w$. 
    Thus, $u$ is accepted from $c_1$, so by the induction hypothesis it is also accepted from a configuration
	$e_1\leq c_1$ with $\|e_1\|_1\leq k|\cB||u|$.
	
For each $q\in\Act(c)$, retain the transition $(q,\sigma,S_q,z_q)$ and allocation $f_q:S_q\to\nat$ used in the original step. Since $e_1\leq c_1$, we can reduce these allocations to values $0\leq t_{q,p}\leq f_q(p)$ such that
$\sum_{q\in\Act(c):\,p\in S_q}t_{q,p}=e_1(p)$ for every $p\in\Act(c_1)$.
Put $T_q=\sum_{p\in S_q}t_{q,p}$ and $e(q)=\max\{0,T_q-z_q\}$ for $q\in\Act(c)$, with $e(q)=\bot$ otherwise. Then $e\leq c$, since $T_q\leq c(q)+z_q$.

From $e$, use the same transitions and give each successor $p\in S_q$ its share $t_{q,p}$, allocating the surplus $e(q)+z_q-T_q\geq0$ to any one successor. This yields $e\sumto{\sigma}e'_1$ with $e'_1\geq e_1$. By \cref{cor:run monotonicity}, the accepting run over $u$ from $e_1$ can be simulated from $e'_1$, completing an accepting run over $w$ from $e$.

Finally,
$\|e\|_1\leq\sum_{q\in\Act(c)}T_q+\sum_{q\in\Act(c)}\max\{0,-z_q\}\leq\|e_1\|_1+k|\cB|\leq k|\cB|(|u|+1)$,
where $\sum_{q\in\Act(c)}T_q=\|e_1\|_1$ by construction.
\hfill\qed

\subsection{Proof of \cref{lem:min-two-phase-linear}}
\label{app:min two phase linear}
Assume $\Ltree(\cB)=\Set{a^n b^m}{n,m\in\bbN,\ m\leq f(n)}$, and fix the constants $H,d,C$ for the letter $b$.
Let $n\in\bbN$ be arbitrary. If $f(n)\leq H$, the desired bound follows after choosing $C_{\cB}\geq H$. Otherwise, set $m=f(n)>H$ and $r=m\bmod d$.

Since $a^n b^m$ is accepted, there is an accepting {run forest} of $\cB$ on $a^nb^m$.

Let $(q_1,v_1),\ldots,(q_t,v_t)$ be the labels of its frontier after reading $a^n$, retaining repeated states as separate nodes. This frontier is nonempty: an empty initial set would accept every word, contradicting $\Ltree(\cB)=L_f$, and all transition successor sets are nonempty. Since {every root of the run forest} starts with counter $0$, and every transition increases the counter of any individual child by at most $|\cB|$, we have that $v_j\leq |\cB|n$ for every $j$. Furthermore, each frontier node also admits an accepting {run tree} over $b^m$, since the run is accepting.

We claim that there is at least one $r$-bounded pair $(q_j,v_j)$. Indeed, if every $(q_j,v_j)$ were $r$-sustaining, then by \cref{prop:residue-synchronization} there is an accepting {run tree} over $b^{m+d}$ from each frontier node, since $m\geq H$ and $m+d\equiv r\pmod d$, thus yielding {an accepting run forest of $\cB$ on $a^n b^{m+d}$}. This contradicts the definition of the language, since $m+d>f(n)$.

Therefore, some frontier pair $(q_j,v_j)$ is $r$-bounded. Applying \cref{lem:linear-min-survival} to its accepting suffix tree gives
$f(n)=m\leq C(v_j+1)\leq C(|\cB|n+1)$.
Thus, for every $n$, either $f(n)\leq H$, or we obtain the bound above. We conclude that
$f(n)\leq\max\{H,C(|\cB|n+1)\}\leq C_{\cB}(n+1)$,
where $C_{\cB}=\max\{H,C(|\cB|+1)\}$ is independent of $n$.
\hfill\qed

\subsection{Proof of \cref{prop:min-common-stride}}
\label{app:min common stride}
The ordered set $\bbN_{\infty}$ is a well-quasi-order, and hence so is its finite product $\bbN_{\infty}^Q$. The sequence $R(0),R(1),\ldots$ therefore contains indices $i<j$ with $R(i)\leq R(j)$. Set $H=i$ and $d=j-i$. For every $m\ge H$ write $m=i+t$ for some $t\ge 0$. Now, by the monotonicity of $\Phi$ we have:
    \[
        R(m)=R(i+t)=\Phi^t(R(i))\leq\Phi^t(R(j))=R(j+t)=R(m+(j-i))=R(m+d).
    \]
\hfill\qed

\subsection{Proof of \cref{prop:residue-synchronization}}
\label{app:residue synchronization}
For $m\geq H$ with $m\equiv r\pmod d$, the values $R_q(m)$ are non-decreasing and have supremum $\theta_{q,r}$.
    \begin{enumerate}
        \item If $(q,v)$ is $r$-sustaining, then $v\geq\theta_{q,r}$ (by \cref{def:residue-threshold}), so $v\ge R_q(m)$ and therefore $b^m$ is accepted from $(q,v)$.
        \item If $(q,v)$ is $r$-bounded, then $v<\theta_{q,r}$, so there are only finitely many values of $m$ for which $v\ge R_q(m)$. Thus, $b^m$ is accepted from $(q,v)$ for only finitely many values of $m$ (with $m\equiv r\pmod d$).
    \end{enumerate}
\hfill\qed

\subsection{Proof of \cref{prop:bounded-parent-bounded-child}}
\label{app:bounded parent bounded child}
Assume by way of contradiction that every child of $(q,v)$ is $r^-$-sustaining. For every sufficiently large $m\equiv r\pmod d$, we have $m-1\geq H$ and $m-1\equiv r^-\pmod d$. By \cref{prop:residue-synchronization}, each child $p$ admits an accepting {run tree} over $b^{m-1}$ with $e(p)$. Attaching these trees after the fixed transition and distribution gives an accepting {run tree} over $b^m$ from $(q,v)$. This contradicts the fact that an $r$-bounded pair accepts only finitely many lengths in residue $r$.
\hfill\qed

\subsection{Proof of \cref{lem:no-nonnegative-effective-cycle}}
\label{app:no nonnegative effective cycle}
Assume by way of contradiction that there is a simple directed cycle
$\tup{q_0,r_0}\xrightarrow{\zeta_1}\tup{q_1,r_1}\xrightarrow{\zeta_2}\cdots\xrightarrow{\zeta_\ell}\tup{q_\ell,r_\ell}$
with $\tup{q_0,r_0}=\tup{q_\ell,r_\ell}=\tup{q,r}$ and $\sum_{j=1}^{\ell}\zeta_j\geq 0$. Since $G_+$ has $M$ vertices, $\ell\leq M$. Moreover, each edge decreases the residue by one modulo $d$, so $\ell\equiv 0\pmod d$.

For each $t\in\bbN$, traverse the cycle $t$ times along a distinguished branch and then attach the original accepting tree of depth $m$. At each edge, assign every side child its threshold and give the remaining counter to the distinguished child. Within a single traversal, every prefix loses at most $\ell W_e\leq MW_e$, so these allocations are feasible from counter $v\geq MW_e$. The nonnegative total cycle weight ensures that each later traversal begins with counter at least $v$.

A side child created after $s\leq t\ell$ steps must read $b^{m+t\ell-s}$. This length is at least $m\geq H$, and its residue agrees with that recorded in $G_+$ because $\ell\equiv0\pmod d$. Its assigned threshold therefore supplies an accepting subtree of exactly that depth by \cref{prop:residue-synchronization}. After the traversals, tree monotonicity supplies the final depth-$m$ subtree. Thus the entire tree accepts $b^{m+t\ell}$.

Thus $(q,v)$ accepts $b^{m+t\ell}$ for every $t\in\bbN$, contradicting that it is $r$-bounded. Since {leftover-graph weights} are integers, every such cycle has weight at most $-1$.
\hfill\qed

\subsection{Proof of \cref{lem:linear-min-survival}}
\label{apx:lem:linear-min-survival}
Set $D=MW_e+|\cB|$ and $V=\max\{1,\Theta,MW_e,3D\}$. There are finitely many triples $(p,s,x)$ with $p\in Q$, $0\leq s<d$, $0\leq x\leq V$, and $(p,x)$ $s$-bounded. By \cref{prop:residue-synchronization}, each triplet admits only finitely many accepted lengths congruent to $s$ modulo $d$. Choose an integer $K\geq H$ bounding all these lengths. Consequently, if $(p,x)$ is $s$-bounded, $x\leq V$, and $b^h$ is accepted with $h\equiv s\pmod d$, then $h\leq K$.

Let $(q,v)$ be $r$-bounded as in the premise of the lemma, and fix an accepting {run tree} over $b^m$ from $(q,v)$. We track a specific branch of the run (from $(q,v)$, but not necessarily to the end of the run) as follows. At each chosen node $(p,x)$ along the run, let $h$ be the remaining length of the suffix to be read, and denote $s=h\bmod d$. By \cref{prop:bounded-parent-bounded-child}, since $(q,v)$ is $r$-bounded, there is always a child that is bounded (for its respective residue). We can therefore  track a branch with the invariant that $(p,x)$ is $s$-bounded. Among such branches, we choose one by the following procedure.

     \begin{description}
        \item[Termination:] We stop the branch if $x\leq V$ or $h\leq K$. 
		Observe that in either case the remaining depth is at most $K$: if $h\le K$ this is by definition, and if $x\le V$ then the choice of $K$ guarantees we cannot accept the remaining suffix $b^h$ with $h>K$.

        Otherwise, let $(p,b,S,z)$ and $e:S\to\bbN$ be the transition and distribution at the current node, and let
$\Bnd=\{p'\in S\mid (p',e(p'))\text{ is }s^-\text{-bounded}\}$.
Note that $\Bnd\neq \emptyset$ by \cref{prop:bounded-parent-bounded-child}.

If some $p'\in\Bnd$ has finite threshold, then $e(p')<\theta_{p',s^-}\leq\Theta\leq V$ (otherwise $(p',e(p'))$ is not bounded, as per \cref{def:residue-threshold}). We then follow this child, and we terminate by reaching the former condition, again with remaining suffix of length at most $K$.

We henceforth assume every child in $\Bnd$ has infinite threshold, and we distinguish two cases.
        \item[Halving step: ]If $|\Bnd|\geq 2$, track a child $p^*\in\Bnd$ of minimum counter value. 
Since $\sum_{p'\in\Bnd}e(p')\leq x+z\leq x+|\cB|$, its counter $x'=e(p^*)$ satisfies
        \begin{equation}
            \label{apx:eq:min-halving-step}
            x'\leq\frac{x+|\cB|}{2}.
        \end{equation}

        \item[Singleton step:]
If $\Bnd=\{p^*\}$ we follow $p^*$. Note that now, every other child is $s^-$-sustaining, so $e(p')\geq\theta_{p',s^-}$ for $p'\in S\setminus\{p^*\}$. Thus, the leftover graph $G_+$ (\cref{def:effective-graph}) contains the edge $\tup{p,s}\xrightarrow{\zeta}\tup{p^*,s^-}$ defined by \cref{eq:min-effective-weight}, and
    \begin{equation}
        \label{apx:eq:min-effective-step}
        e(p^*)=x+z-\sum_{p'\in S\setminus\{p^*\}}e(p')\leq x+\zeta.
    \end{equation}

{Here $x+\zeta$} is the largest counter that can be assigned to $p^*$ after reserving the siblings' thresholds.

    \end{description}
We track a path in the run according to this procedure, and along the path mark which steps are Halving steps and which are Singleton steps. We turn to reason about the length of this path, and show that it is linearly bounded.

To this end, we first bound the maximal length of a block of $t\geq 1$ consecutive singleton steps, beginning with counter $x$. Consider such a block. By the definition of singleton steps, it induces a path in $G_+$ of the form
$\tup{p_0,s_0}\xrightarrow{\zeta_1}\tup{p_1,s_1}\xrightarrow{\zeta_2}\cdots\xrightarrow{\zeta_t}\tup{p_t,s_t}$.
Moreover, since we do not terminate in these steps, then at the source of every step, the counter is greater than $V\geq MW_e$, the remaining depth is greater than $K\geq H$, and the pair is bounded for its residue.

By \cref{lem:no-nonnegative-effective-cycle}, every simple cycle along this walk has weight at most $-1$, and length at most $M$ (the size of $G_+$).
This also applies to cycles obtained after removing earlier cycles, since the lemma covers every simple cycle in \(G_+\) based at a vertex visited by the original walk.

We remove simple cycles from this path until a simple path remains. The simple path has at most $M-1$ edges, and each removed cycle has at most $M$ edges. {Let $c$ be the number of cycles removed. Then} $t\leq cM+(M-1)$, so $c\geq(t-M+1)/M$. Bounding the effect of each cycle by $-1$, we can bound the total effect of this path as follows.
    \begin{equation}
        \label{apx:eq:min-walk-weight}
        \sum_{j=1}^{t}\zeta_j
        \leq-\frac{t-M+1}{M}+(M-1)W_e.
    \end{equation}

Let $x=y_0,y_1,\ldots,y_t$ be the actual counters along this block (recall that the $\zeta$ are just the leftovers according to $G_+$). By \cref{apx:eq:min-effective-step}, $y_j-y_{j-1}\leq\zeta_j$ for $1\leq j\leq t$. Since $y_t\geq0$ (as this is a legal run), we obtain the telescopic sum $-x\leq y_t-y_0\leq\sum_{j=1}^{t}\zeta_j$. Together with \cref{apx:eq:min-walk-weight}, this yields
$-x\le -\frac{t-M+1}{M}+(M-1)W_e$,
and by simple arithmetic and rearranging we obtain the bound on the length of the block:
    \begin{equation}
        \label{apx:eq:min-block-length}
        t\leq M(x+MW_e+1).
    \end{equation}

Apply the same cycle decomposition to each prefix of the block. Every removed cycle has negative weight, while the remaining simple path has at most $M-1$ edges, each of weight at most $W_e$. The counter increase in any prefix is therefore at most $(M-1)W_e\leq MW_e$, giving
    \begin{equation}
        \label{apx:eq:min-block-counter}
        y_j\le x+MW_e \text{ for every } 0\le j\le t.
    \end{equation}

\begin{figure}[htbp]
    \centering
    \begin{tikzpicture}[shorten >=1pt,
     dot/.style={circle,fill,inner sep=1.5pt},
     lab/.style={font=\small,align=center}]
     \node[dot,label=above:$x_1$] (x1) at (0,0) {};
     \node[dot] (y1) at (2.5,0) {};
     \node[dot,label=above:$x_2$] (x2) at (5,0) {};
     \node[dot] (y2) at (7.5,0) {};
     \node[dot,label=above:$x_n$] (xn) at (10,0) {};
     \node[dot] (yn) at (12.5,0) {};
     \draw[->] (x1) -- node[lab,above=9pt] {singleton steps} (y1);
     \draw[->,dashed] (y1) -- node[lab,above=9pt] {halving steps}
       node[lab,below=9pt] {at least one} (x2);
     \draw[->] (x2) -- node[lab,above=9pt] {singleton steps} (y2);
     \node at (8.75,0) {$\cdots$};
     \draw[->] (xn) -- node[lab,above=9pt] {singleton steps} (yn);
     \foreach \a/\b/\j in {0/2.5/1,5/7.5/2,10/12.5/n} {
      \draw[decorate,decoration={brace,mirror,amplitude=4pt}]
        (\a,-.2) -- node[lab,below=5pt] {$t_{\j}$ steps} (\b,-.2);
     }
    \end{tikzpicture}
\caption{Decomposition of the tracked non-terminating prefix into maximal singleton blocks. Block $j$ starts with counter $x_j$ and contains $t_j$ steps. Successive singleton blocks are separated by at least one halving step. Initial and final halving sequences, the optional terminating step, and the remaining suffix are omitted. The display is schematic for several blocks; when $n=0$, there are no singleton blocks.}
    \label{apx:fig:singleton-block-decomposition}
    \end{figure}
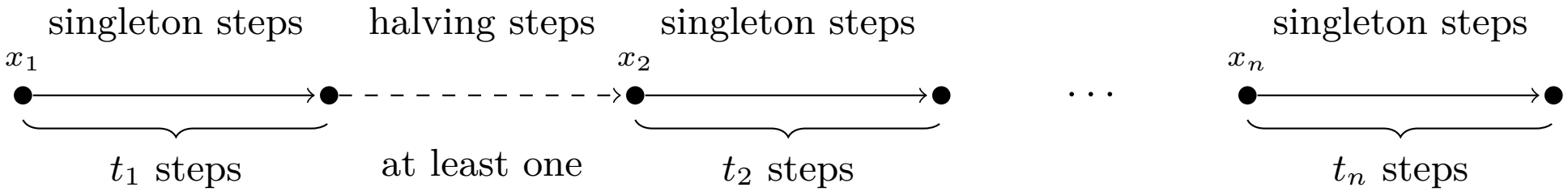

We now return to the entire tracked branch, and split it around the blocks of consecutive singleton steps. Let $x_1,\ldots,x_n$ be the counters at the beginnings of the maximal singleton blocks, and let $t_j$ be the length of block $j$, as illustrated in \cref{apx:fig:singleton-block-decomposition}. If there are no such blocks, take $n=0$. Between two successive blocks there is therefore at least one halving step.

By \cref{apx:eq:min-block-counter,apx:eq:min-halving-step}, the counter immediately after the first such step is at most
$(x_j+MW_e+|\cB|)/2=(x_j+D)/2\le (x_j+\frac13 x_j)/2\leq\frac23x_j$,
where the first inequality follows from $x_j>V\geq 3D$ (by the choice of $V$). Every further halving step only decreases the counter, since the counter remains above $V\geq |\cB|$ (otherwise the branch terminates). Thus, $x_{j+1}\leq\frac23x_j$.

By the same reasoning, we have $x_1\leq v$ if $n>0$ (i.e., either $x_1$ is the first counter, or $x_1$ is obtained after a certain number of halving steps).
\begin{remark}
For the separation argument, we could end the proof now, showing that $m$ is bounded by $O(v\log v)$. Indeed, each singleton block has length \(O(v)\), and there are \(O(\log v)\) such blocks because \(x_{j+1}\leq \frac23x_j\). Each intervening, initial, or final sequence of halving steps also has length \(O(\log v)\): its initial counter is at most \(v+MW_e\), and each step leaves at most two thirds of the previous counter value. Thus, the total number of halving steps is \(O((\log v)^2)\); the remaining suffix has bounded length. This weaker bound would suffice to separate the quadratic SUM language from TREE. To establish the stated linear bound, however, we use more careful accounting below.
\end{remark}
We proceed to bound the \emph{sum} of the counters $x_j$, which becomes useful in the following. To this end, we have
    \begin{equation}
        \label{apx:eq:min-block-starts}
        \sum_{j=1}^{n}x_j\leq v\sum_{j\geq0}\left(\frac23\right)^j=3v,
\qquad n\leq v{.}
    \end{equation}

The sum bound follows from the geometric decay $x_{j+1}\leq \frac 2 3 x_j$ and $x_1\leq v$. The count bound follows because the \(x_j\) are integers satisfying \(v\geq x_1>x_2>\cdots>x_n>V\geq0\). Both bounds also hold when \(n=0\).

Write $T=\sum_{j=1}^{n}t_j$ for the total number of singleton steps and $L$ for the total number of halving steps. There is at most one additional step to a bounded child with finite threshold, after which the branch tracking terminates. Since the remaining suffix after termination is of length at most $K$, we have
    \begin{equation}
        \label{apx:eq:min-branch-length}
        m\leq T+L+K+1.
    \end{equation}
Summing \cref{apx:eq:min-block-length} (plugging in $x_j$ for $x$) and using \cref{apx:eq:min-block-starts} gives
    \begin{equation}
        \label{apx:eq:min-total-effective}
        T\leq M\sum_{j=1}^{n}x_j+nM(MW_e+1)
        \leq3Mv+vM(MW_e+1).
    \end{equation}

To bound $L$, let $u$ and $u'$ denote the counters immediately before and after a certain {(non-terminating)} step, respectively.
    \begin{itemize}
        \item For a halving step, $u>V\geq3D\geq3|\cB|$, so \cref{apx:eq:min-halving-step} gives $u'\leq(u+|\cB|)/2\le \frac23 u<u$.
In particular, as the counters are integers, $u'\leq u-1$.
    \item For a singleton step,
\cref{apx:eq:min-effective-step} gives $u'-u\leq\zeta\leq W_e$ (for the appropriate $\zeta$ as captured by $G_+$ in \cref{def:effective-graph}).
    \end{itemize}
Consider the prefix consisting of all singleton and halving steps, ending before the terminating finite-threshold step (if it ever occurs). Its final counter is non-negative and at most $v+TW_e-L$, so $L\leq v+TW_e$. Substituting this bound into \cref{apx:eq:min-branch-length} and then using \cref{apx:eq:min-total-effective}, we obtain
    \[
        \begin{aligned}
            m&\leq v+(W_e+1)T+K+1\\
             &\leq v+(W_e+1)\bigl(3Mv+(v+1)M(MW_e+1)\bigr)+K+1.
        \end{aligned}
    \]
The right-hand side is linear in $v$, with coefficients depending only on $\cB$. Therefore $m\leq C(v+1)$ for a constant $C=C(\cB)$, as required.
\hfill \qed

\section{Decision Problems: Algorithms and Proofs}
\label{app:decision-problems}
\gpttodo{Moved the detailed development of Section~\ref{sec:decision-problems} here, including all three algorithms and the reset-net figure. The body retains the main results and their intuition.}

Numerical inputs are encoded in binary unless stated otherwise. Write $k=|Q|$ and let $|\cA|$ be the maximum absolute transition weight defined in Section~\ref{sec:prelim}. Complexity is measured in the full encoded input size, including explicitly listed transitions, successor sets, and initial sets. We use the fast-growing complexity classes $\mathbf F_\omega$ (Ackermannian) and $\mathbf F_{\omega^\omega}$ (Hyper-Ackermannian), with primitive-recursive many-one reductions for hardness~\cite{schmitz2013complexity}. The reductions constructed here are polynomial-time. The upper bounds apply to binary encodings and hence also to unary encodings; the cited lower-bound constructions already use unary encodings.

\subsection{Emptiness: algorithms and proofs}
\label{app:decision-emptiness}
We first consider the \emph{emptiness problem}: given an AOCN $\cA$, decide whether {$\Lsem(\cA)=\emptyset$}. We prove \cref{thm:emptiness-complete}.

We start with a backward coverability procedure, using monotonicity and the well-quasi-order on configurations from Section~\ref{sec:closure}. Starting with the minimal accepting configurations, we repeatedly add minimal predecessors until the represented upward-closed set stabilizes. We then test whether it contains an initial configuration. Fix $\sem\in\{\SUM,\MIN\}$ for this construction.

\subsubsection{Ackermannian decidability of the emptiness problem}
For a set $B$ of configurations or requirement vectors, write $\Up B=\{c\mid \exists b\in B:\ b\leq c\}$ for its upward closure and $\Min(B)$ for its minimal elements under the corresponding order $\leq$. The set $\Min(B)$ is the \emph{minimal basis} of $\Up B$: it is the unique antichain generating the same upward closure, so $\Up\Min(B)=\Up B$. These bases are finite for the orders used here.

Define $\Cov(B)$ to be the set of configurations $c$ such that there exist $a\in\Sigma$, $b\in B$, and a configuration $c'$ with $c\semto{a}{\sem}c'$ and $b\leq c'$.
Intuitively, $c\in \Cov(B)$ if it covers some configuration of $B$ in a single step.
Thus, $\Cov(B)$ is the set of configurations from which the upward closure
$\Up B$ can be reached in one step.

The \emph{minimal accepting configurations} are
$B_0=\{c\in\{0,\bot\}^Q\mid\Act(c)\subseteq F\}$.
This includes the all-$\bot$ configuration. Since comparable configurations have equal support, $B_0$ is the minimal basis of the accepting set. Algorithm~\ref{alg:emptiness} repeatedly adds predecessors and minimizes the resulting basis until its upward closure stabilizes. It then tests whether an initial configuration belongs to that closure.

\begin{algorithm}[H]
	\caption{\textsc{Emptiness}$(\cA)$}
	\label{alg:emptiness}
	\begin{algorithmic}[1]
		\Require AOCN $\cA=\langle Q,\Sigma,\cI,\Delta,F\rangle$
		\Ensure \textbf{true} iff {$\Lsem(\cA)=\emptyset$}

		\State $B\gets B_0$
		\Repeat
		\State $B'\gets B$
		\State $B\gets\Min\bigl(B\cup\Cov(B)\bigr)$
		\Until{$B=B'$}

		\If{$\exists I\in\cI,\ \exists b\in B:\ b\leq c_I$}
		\Return \textbf{false}
		\Else
		\Return \textbf{true}
		\EndIf
	\end{algorithmic}
\end{algorithm}

To implement each iteration, we compute a finite basis for the predecessors by a bounded search.

\begin{lemma}[Effective computation of predecessors]
\label{lem:effective-predecessors}
\label{cor: compute min cov}
Let $M\in\bbN$, and let $B$ be a finite set of configurations with $\|b\|_\infty\leq M$ for every $b\in B$. Then $\Min(\Cov(B))$ can be computed in time elementary in $M$ and the encoded sizes of $\cA$ and $B$.
\end{lemma}

\begin{proof}
If $B=\emptyset$, the result is empty. Otherwise, put $C=kM+|\cA|$. We first show that every $c\in\Min(\Cov(B))$ has norm at most $C$. Fix a step from such a $c$ to a configuration $u\geq b$ for some $b\in B$. If $c(q)>C$ for an active state $q$, then its allocation satisfies
$\sum_{p\in S_q}d_q(p)=c(q)+z_q>kM$.
Since $|S_q|\leq k$, some $p\in S_q$ receives $d_q(p)>M$. Decrease $c(q)$ and $d_q(p)$ by one, leaving all other choices unchanged. The resulting step is legal and preserves the successor support, which is $\Act(b)$. At coordinates other than $p$ the successor remains $u$. At $p$, the changed contribution is still at least $M\geq b(p)$. Under $\SUM$ this contribution alone suffices; under $\MIN$ all other contributions were already at least $b(p)$ because $u\geq b$. Thus the new successor still covers $b$, contradicting minimality of $c$ in $\Cov(B)$. This proves the bound.

We can therefore enumerate all candidates in $\{\bot,0,\ldots,C\}^Q$. For each candidate $c$, test whether $c\in\Cov(B)$ by trying every letter, every choice of a transition at each active state, and every allocation of the available counters among its successors. Each allocation entry is at most $C+|\cA|$, so this is a finite search. Discard choices that do not define a legal step, and retain $c$ if some resulting successor covers an element of $B$.

Finally, compare the retained candidates pairwise and remove every nonminimal one. All minimal predecessors occur among the candidates, so the result is exactly $\Min(\Cov(B))$. There are $(C+2)^k$ candidates, and each step uses at most $k^2$ allocation entries from a bounded interval. Thus the entire search, including the comparisons, has elementary cost in the stated parameters.
\end{proof}

We can now show that \cref{alg:emptiness} terminates, and analyze its complexity.
\begin{lemma}
	\label{lem:termination}
	\cref{alg:emptiness} terminates within an Ackermannian number of iterations.
\end{lemma}

\begin{proof}
Let $B_i$ be the basis after $i$ iterations, and put $U_i=\Up B_i$. The update gives $U_i\subseteq U_{i+1}$. Since the configuration order is a well-quasi-order, this increasing sequence of upward-closed sets stabilizes after a finite number of iterations. Uniqueness of minimal bases then gives $B_i=B_{i+1}$, so the algorithm terminates.

To bound the number of iterations, first bound the counters that they introduce. Put $N=2+k+|\cA|$. We claim that every configuration in $B_i$ has norm at most $N^{i+1}$. This holds initially because all active counters in $B_0$ are zero. If it holds at iteration $i$, then the bound in the proof of \cref{lem:effective-predecessors} bounds every new minimal predecessor by
$kN^{i+1}+|\cA|\leq N^{i+2}$,
which proves the claim by induction.

At each strict iteration choose $b_i\in B_{i+1}\setminus U_i$. These witnesses form a bad sequence: if $i<j$ and $b_i\leq b_j$, then $b_i\in U_{i+1}\subseteq U_j$ would imply $b_j\in U_j$, contrary to its choice. Moreover, $\|b_i\|_\infty\leq N^{i+2}$. This bounds the growth of the witnesses as well as ruling out increasing pairs. More precisely, for the fixed elementary function $f(x)=x^{x+2}+1$, we have $\|b_i\|_\infty<f(N+i)$, so the sequence is $N$-controlled in the terminology of~\cite{figueira2011ackermannian}.

The configuration space is $\bigsqcup_{S\subseteq Q}\nat^S$, with one component for each support. The controlled bad-sequence bound for finite disjoint unions~\cite[Proposition~5.2]{figueira2011ackermannian} therefore gives an Ackermannian bound $L$ on the number of strict iterations. Here $k$ and $N$ are bounded by elementary functions of the encoded input size.

It remains to account for the work within these iterations. Use the single bound $C=N^{L+2}$ for every basis configuration and predecessor candidate examined, including in the final iteration that detects stabilization. Each basis then has at most $(C+2)^k$ elements. By \cref{lem:effective-predecessors}, computing predecessors has elementary cost in $C$ and the input size; forming the union with the current basis, minimizing it by pairwise comparisons, and testing equality have the same kind of bound. There are at most $L+1$ iterations, so the total work is elementary in $L$ and the input size. Such overhead preserves the Ackermannian bound.
\end{proof}

It remains to prove the correctness of the algorithm. This is justified by the following.
\begin{lemma}[Correctness of \cref{alg:emptiness}]
	\label{lem:emptiness-correctness}
After $i$ iterations of \cref{alg:emptiness}, $\Up B$ is the set of configurations from which an accepting configuration can be reached in at most $i$ transitions.
\end{lemma}
\begin{proof}
Let $B_i$ be the basis after $i$ iterations and put $U_i=\Up B_i$. Initially, $U_0$ is exactly the accepting set. Monotonicity makes $\Cov(B_i)$ upward-closed, and the update therefore gives
$U_{i+1}=U_i\cup\Cov(B_i)$.
By definition, $\Cov(B_i)$ consists of the configurations that reach $U_i$ in one step. Induction proves that $U_i$ is exactly the set from which acceptance is reachable within $i$ steps.

At stabilization, $U_i$ contains precisely all configurations from which acceptance is reachable in finitely many steps. Thus the language is nonempty exactly when $c_I\in U_i$ for some $I\in\cI$, equivalently when $b\leq c_I$ for some $b\in B_i$. This is the algorithm's final test, with its answer negated to decide emptiness.
\end{proof}

\begin{theorem}
	\label{thm:emptiness in ackermann}
	The emptiness problem for AOCNs is decidable in Ackermannian complexity under both the SUM and the MIN semantics.
\end{theorem}

\subsubsection{Ackermann-hardness of the emptiness problem}
\label{apx:ack hardness emptiness}
We proceed with a lower bound matching the upper bound of \cref{thm:emptiness in ackermann}. 
We show a reduction from the coverability problem for Reset Petri Nets, which is Ackermann-hard~\cite{schnoebelen2010revisiting}.
We recall the definition of reset Petri nets, which are {presented in~\cite{10.1007/BFb0055044}}.

\begin{definition}[Reset Petri Net]
	A \emph{Reset Petri Net} is a pair $\mathcal N=\langle P,T\rangle$,
	where $P$ is a nonempty finite set of places and $T$ is a finite set of transitions.
	Each transition is a triple $t=(\mathrm{cost}_t,\mathrm{gain}_t,R_t)$,
	where $\mathrm{cost}_t,\mathrm{gain}_t:P\to\nat$ give its input
	and output edge weights, and $R_t\subseteq P$ is its set of
	\emph{reset places}.
	We require $\mathrm{cost}_t(p)=0$ for $p\in R_t$, since a reset arc replaces
	the input arc at that place.
	A \emph{marking} $M\in\bbN^P$ records the number of tokens at each place.
	A transition $t\in T$ is \emph{enabled} at $M$ if
	$M(p)\geq\mathrm{cost}_t(p)$ for every $p\notin R_t$.
	Firing an enabled transition, written $M\xrightarrow{t}_{\mathcal N}M'$,
	yields $M'(p)=\mathrm{gain}_t(p)$ for $p\in R_t$, and
	$M'(p)=M(p)-\mathrm{cost}_t(p)+\mathrm{gain}_t(p)$ for $p\notin R_t$.
	A marking $M$ is \emph{reachable} from $M_0$ if there is a finite sequence
	of enabled firings from $M_0$ to $M$, possibly empty; we write
	$M_0\xrightarrow{*}_{\mathcal N}M$.
	The \emph{coverability problem} asks, given $\mathcal N$ and markings
	$M_0,M_f$, whether some reachable marking $M$ satisfies $M_f\leq M$,
	where the order is componentwise.
\end{definition}

For the reduction, it suffices to consider the subclass in which
$\mathrm{gain}_t(p)=0$ for every $p\in R_t$ and for every $p\notin R_t$ either $\mathrm{cost}_t(p)=0$, or $\mathrm{gain}_t(p)=0$.
For this subclass, define the \emph{effect vector}
$v_t(p)=\mathrm{gain}_t(p)-\mathrm{cost}_t(p)$ for every $p\in P$. A transition is then enabled exactly
when $M(p)+v_t(p)\geq0$ for every $p\notin R_t$, and firing it gives
$M'(p)=0$ on $R_t$ and $M'(p)=M(p)+v_t(p)$ elsewhere.

Coverability is Ackermann-hard even with these restrictions. The result
in~\cite{schnoebelen2010revisiting} is stated for reset counter machines,
which can be translated in polynomial time into nets satisfying the
restrictions above, while preserving coverability. Thus this restricted
class suffices for our lower bound.

\begin{figure}[t]
	\centering
	\begin{minipage}{0.27\textwidth}
		\centering
		\scalebox{0.9}{%
		\begin{tikzpicture}[shorten >=1pt,node distance=3cm,on grid,auto]
			\node at (0,1) [state] (p) {$p$};
			\node at (0,-1) [state] (q) {$q$};
			\node at (1.5,0) [draw,rectangle] (t) {$t$};
			\node at (3,0) [state] (u) {$u$};
			
			\path[every node/.style={sloped,anchor=south,auto=false}, ->]
			(p) edge node {$2$} (t)
			(q) edge [dashed] node [below] {reset} (t)
			(t) edge node {$3$} (u)
			;
		\end{tikzpicture}}

		\small (a) Reset Petri Net transition
	\end{minipage}
	\hfill
	\begin{minipage}{0.69\textwidth}
		\centering
		\scalebox{0.9}{%
		\begin{tikzpicture}[shorten >=1pt,node distance=3cm,on grid,auto]
			\node at (-1.7,-0.2) (start) {start};
			
			\node at (0,2.2) [state] (ub) {$\overline u$};
			\node at (0,0.4) [state] (pb) {$\overline p$};
			\node at (0,-1.4) [state] (qb) {$\overline q$};
			\node at (0,-3.1) [state,accepting] (r) {$r$};
			
			\node at (2.4,2.2) [state] (u) {$u$};
			\node at (2.4,0.4) [state] (p) {$p$};
			\node at (2.4,-1.4) [state] (q) {$q$};
			
			\node at (1.4,-3.1) [draw,rectangle] (ur) {};
			
			\node at (5.8,-3.1) [state,accepting] (s) {$s$};
			\node at (5.8,0.4) [state,accepting] (f) {$f$};
			
			\draw[->] (start) -- (ub);
			\draw[->] (start) -- (pb);
			\draw[->] (start) -- (qb);
			\draw[->] (start) -- (r);
			
			\path[every node/.style={sloped,anchor=south,auto=false}, ->]
			(ub) edge node {$a_M,M_0(u)$} (u)
			(pb) edge node {$a_M,M_0(p)$} (p)
			(qb) edge node {$a_M,M_0(q)$} (q)
			
			(u) edge [loop above] node {$a_t,+3$} ()
			(p) edge [loop above] node {$a_t,-2$} ()
			(q) edge node [above] {$a_t,0$} (s)
			
			(r) edge node [below] {$a_t,0$} (ur)
			(ur) edge [bend right=25] (r)
			(ur) edge (q)
			
			(u) edge node {$a_{\mathtt{final}},-M_f(u)$} (f)
			(p) edge node {$a_{\mathtt{final}},-M_f(p)$} (f)
			(q) edge node [below] {$a_{\mathtt{final}},-M_f(q)$} (f)
			;
			
			\draw[->]
			(r) edge[loop below]
			node[below] {$a_M,0 \mid a_{\mathtt{final}},0$} ();
			
			\draw[->]
			(s) edge[loop above]
			node[above] {$\Sigma\setminus\{a_M\},0$} ();
		\end{tikzpicture}}

		\small (b) Corresponding AOCN
	\end{minipage}
	
	\caption{A Reset Petri Net transition and its AOCN simulation.
		The transition consumes two tokens from $p$, resets $q$, and produces
		three tokens in $u$. In the simulating AOCN, the states $\overline u,\overline p,\overline q$ initialize the marking, $r$ supplies zero-valued copies of reset places, $s$ collects
		discarded values, and $f$ is used for the final coverability test. The sink has no $a_M$-transition.}
	\label{apx:fig:reset-net-gadget}
\end{figure}

\begin{theorem} \label{apx:thm:emptiness ackermann hard}
	The emptiness problem for AOCNs is Ackermann-hard under both the SUM
	and the MIN semantics.
\end{theorem}
\begin{proof}
We construct a polynomial-time reduction from reset-net coverability to AOCN nonemptiness. The same map reduces the complement of coverability to emptiness. Since $\mathbf F_\omega$ is deterministic and closed under complement, the complement of an $\mathbf F_\omega$-hard problem is also $\mathbf F_\omega$-hard under the same reductions. This proves the required hardness of emptiness.

	Let $\mathcal N$ be a Reset Petri Net in the restricted subclass above, with places $P$ and transitions $T$, and consider an instance of coverability from initial marking $M_0$ to target marking $M_f$.
	
	We start with an intuitive overview of the reduction. We construct an AOCN $\cA$ whose states include the places $P$, and additional fresh states $r,s$. The alphabet of $\cA$ is essentially the transitions in $T$. 
	After an initialization phase, we ensure that each state $p$ has counter value $M_0(p)$. Then, upon reading a transition $t\in T$ with update $v_t$ and reset $R_t$, the AOCN $\cA$ simulates the Petri Net as follows:
	\begin{itemize}
		\item Each state $p\notin R_t$ has its counter updated by $v_t(p)$. 
		\item Each state $p\in R_t$ moves all its counter to $s$, and receives counter $0$ from $r$.
	\end{itemize}
	We ensure that $r$ remains active and with counter $0$, so we can use it to reset states.
	Finally, a special ending symbol ensures that each state $p\in P$ has counter value at least $M_f(p)$, thus ensuring coverability. 
	We now turn to the precise details.

	We construct an AOCN $\cA=\tup{Q,\Sigma,\cI,\Delta,F}$ as follows. The states are
	$Q=P\cup\overline P\cup\{r,s,f\}$, with $\overline P=\{\overline p\mid p\in P\}$,
	where $r,s,f$ are fresh states, and $\overline{P}$ is a disjoint copy of $P$.
	The alphabet of $\cA$ is $\Sigma=\{a_M,a_{\mathtt{final}}\}\cup\{a_t\mid t\in T\}$. That is, we have a letter $a_t$ for every transition $t\in T$ of the Petri Net, as well as two new symbols $a_M$ and $a_{\mathtt{final}}$.
	The initial family is $\cI=\{\overline{P}\cup\{r\}\}$. That is, we universally start in all the states in $\overline{P}$ as well as in $r$.
	The accepting states are $F=\{r,s,f\}$. 
	We now describe the transitions and explain the intuition behind the construction. See \cref{apx:fig:reset-net-gadget} for an illustration.

	The letter $a_M$ serves as an initializing phase, with the transitions $(\overline p,a_M,\{p\},M_0(p))$ for every $p\in P$ and $(r,a_M,\{r\},0)$. There are no other transitions on $a_M$, and therefore it must be read as the first letter, and only then. After reading $a_M$, each state $p$ has counter value $M_0(p)$, and $r$ has counter $0$. Thus, we simulate the initial marking $M_0$.
	
	Next, for every letter $a_t$ with $t\in T$, let $v_t$ and $R_t$ be the associated vector and reset set. We define the following transitions:
	\begin{itemize}
		\item For every $p\notin R_t$ we add $(p,a_t,\{p\},v_t(p))$. Intuitively, $p$ returns to itself and adds $v_t(p)$, thus maintaining the correct marking after applying $t$.
		\item For every $p\in R_t$, we add the transition $(p,a_t,\{s\},0)$, which transfers its entire counter value to $s$. 
        The transition listed in the next bullet simultaneously restores $p$ with counter zero.
		\item We add the transition $(r,a_t,\{r\}\cup R_t,0)$. {The state $r$ remains active} and has counter $0$. Thus, after this transition, all the states in $R_t$ are active again, now with counter $0$.
		\item We add the transition $(s,a_t,\{s\},0)$. Intuitively $s$ is an accepting sink, and we do not care about its counter value.
	\end{itemize}   
	Finally, for the letter $a_{\mathtt{final}}$, we add the following transitions:
	\begin{itemize}
		\item $(p,a_{\mathtt{final}},\{f\},-M_f(p))$ for every $p\in P$. Thus, in order to read the final letter, each state $p$ must have at least the final marking $M_f(p)$.
		\item We add the transitions $(r,a_{\mathtt{final}},\{r\},0)$ and $(s,a_{\mathtt{final}},\{s\},0)$, allowing $r$ and $s$ to read the final letter.
	\end{itemize}
	
The construction has polynomial encoded size. After $a_M$, the invariant is that every $p\in P$ is active with counter equal to the current marking, while $r$ is active with counter zero. For a letter $a_t$, each nonreset place has exactly one incoming contribution, equal to its updated marking; each reset place receives only zero from $r$. Thus the invariant is preserved under both semantics. Contributions may merge at $s$, but its nonnegative counter has no effect on the simulation. A letter $a_t$ is enabled exactly when the corresponding net transition is enabled.

Because $P\neq\emptyset$ and the place states are not accepting, an accepted word must have the form $a_Ma_{t_1}\cdots a_{t_n}a_{\mathtt{final}}$. No further letter can follow, since $f$ has no outgoing transitions. The final letter is enabled exactly when the simulated marking covers $M_f$. Hence
$M_0\xrightarrow{*}_{\mathcal N}M\geq M_f$ for some $M$ if and only if $\Lsem(\cA)\neq\emptyset$.
The case $n=0$ represents immediate coverability from $M_0$.
\end{proof}

The Ackermannian upper bound of \cref{thm:emptiness in ackermann} together with the matching lower bound of \cref{apx:thm:emptiness ackermann hard} {proves} \cref{thm:emptiness-complete}.

\subsection{Universality: algorithms and proofs}
The \emph{universality problem} asks whether $\Lsem(\cA)=\Sigma^*$. OCN trace universality already supplies an Ackermannian lower bound under both semantics~\cite{Hofman2018}. For $\SUM$, a forward exploration of sets of configurations gives a Hyper-Ackermannian upper bound. For $\MIN$, a backward procedure on requirement vectors yields a matching Ackermannian upper bound. The exact complexity of $\SUM$ universality between these bounds remains open.

\subsubsection{Universality for SUM Semantics}
\label{app:decision-sum-universality}
We briefly recall the universality algorithm for OCNs~\cite{Hofman2018}. After reading a prefix, we record in a vector the maximum reachable counter at each state, with $\bot$ marking an unreachable state. Smaller counters at the same state can be discarded by monotonicity. If the resulting vector has the same active states as an already explored vector and is componentwise greater than or equal to it, we do not explore it further: any suffix rejected from every state and counter represented by the larger vector is also rejected from every state and counter represented by the smaller one. Well-quasi-order arguments ensure termination.

For AOCNs, instead of keeping track of states and counters, we need to keep track of several configurations. To this end, we introduce the notion of \emph{macro-states}, which represent the disjunction of all reachable configurations after reading a prefix. Fix an AOCN $\cA = \tup{ Q, \Sigma, \cI, \Delta, F}$ and use $\SUM$ transitions throughout this subsubsection.
A \emph{macro-state} is a finite antichain of configurations. 

For a finite set $X$, let $\Max(X)=\{c\in X:\nexists c'\in X\text{ with }c<c'\}$, where $c<c'$ means $c\leq c'$ and $c\neq c'$. Define
$\delta(M,a)=\Max\{c'\mid\exists c\in M:\ c\sumto{a}c'\}$.
Each successor set is finite because there are finitely many transition choices and finite counter allocations. Extend the transition function by $\delta(M,\varepsilon)=M$ and $\delta(M,wa)=\delta(\delta(M,w),a)$. The empty macro-state is allowed; it represents the absence of any run.

A macro-state $M$ is \emph{rejecting} if every configuration in it has at least one active non-accepting state. That is, $\Act(c)\cap (Q\setminus F)\neq \emptyset$ for every $c\in M$.

Macro-states are naturally equipped with an ordering, as follows.
%
%
\begin{definition}[Majoring Order]
	\label{def:maj ordering}
	Given two macro-states $M_1, M_2$, we define the \emph{majoring order} by
	$M_1 \lemaj M_2$ if for every $c_1 \in M_1$ there exists $c_2 \in M_2$ such that $c_1 \le c_2$.
\end{definition}

For a macro-state $M$, write $\|M\|=\max(\{0,|M|\}\cup\{\|c\|_\infty:c\in M\})$. Thus the norm bounds both the number of configurations and their active counter values. The following is a result of~\cite{balasubramanian2020complexity}.
\begin{lemma}[Controlled majoring sequences]
\label{lem:majoring wqo}
Fix a strictly increasing primitive-recursive function $g:\nat\to\nat$ with $g(x)\geq x+1$. There is a Hyper-Ackermannian bound $H_g(k,n)$ such that, for every state set $Q$ of size $k$ and every $n\geq1$, every bad sequence of macro-states $M_0,\ldots,M_{\ell-1}$ under $\lemaj$ satisfying
$\|M_i\|\leq g^i(n)$ for all $0\leq i<\ell$
has length $\ell\leq H_g(k,n)$. Here $g^i$ denotes $i$-fold iteration, and the bound is uniform in $k$ and $n$.
\end{lemma}
\begin{proof}
Regard a configuration as its counter vector, with inactive coordinates replaced by zero, labelled by its support. Distinct supports are incomparable. This is the labelled-vector setting $\Gamma_q\times\nat^d$ treated in Section~8 of~\cite{balasubramanian2020complexity}, with $q=2^k$ and $d=\max\{2,k\}$ (padding with zeros if necessary). Grouping each macro-state by support gives an element of $\mathcal{P}_{\mathrm f}(\nat^d)^q$. This preserves and reflects majoring, and the product norm is at most $\|M\|$, so the resulting sequence is bad and $(g,n)$-controlled in the sense of Definition~2.4.
Theorem~4.5 gives an explicit ordinal-indexed length bound, with ordinal parameter $\omega^{\omega^{d-1}\cdot q}$. Theorem~7.2 classifies the bound at fast-growing function level $\omega^{d-1}\cdot q$ for fixed $d,q$. To obtain a uniform complexity bound, use the explicit bound of Theorem~4.5 with $d=\max\{2,k\}$ and $q=2^k$, absorbing these parameters into the input argument. The indices $\omega^{d-1}\cdot q$ are below $\omega^\omega$, yielding the stated Hyper-Ackermannian upper bound~\cite{schmitz2013complexity}.
\end{proof}

The majoring order respects rejection, both locally and for a suffix, as the following lemmas show.
\begin{lemma}[Downward Closure of Rejection] \label{lem:downward-rejection}
	If $M_1 \lemaj M_2$ and $M_2$ is a rejecting macro-state, then $M_1$ is also a rejecting macro-state.
\end{lemma}
\begin{proof}
	Let $c_1 \in M_1$. Since $M_1 \lemaj M_2$, there exists $c_2 \in M_2$ such that $c_1 \le c_2$.
	By definition of $\le$, $c_1$ and $c_2$ share the exact same set of active states, i.e., $\Act(c_1)=\Act(c_2)$. Thus, $\Act(c_1)\cap (Q\setminus F)=\Act(c_2)\cap (Q\setminus F)\neq \emptyset$, so $c_1$ is rejecting.
	Since this holds for every $c_1 \in M_1$, $M_1$ is rejecting.
\end{proof}
\begin{lemma}[Monotonicity of Macro-transitions] \label{lem:macro-monotonicity}
	If $M_1 \lemaj M_2$, then for every word $w \in \Sigma^*$ it holds that $\delta(M_1, w) \lemaj \delta(M_2, w)$.
\end{lemma}
\begin{proof}
	It suffices to prove this for a single letter $a \in \Sigma$, and the result follows by induction.
	Let $c'_1 \in \delta(M_1, a)$. By definition, there is $c_1 \in M_1$ such that $c_1 \xrightarrow{a} c'_1$.
	Since $M_1 \lemaj M_2$, there exists $c_2 \in M_2$ such that $c_1 \le c_2$. 
	By the monotonicity of AOCNs, there exists $c'_2$ such that $c_2 \xrightarrow{a} c'_2$ and $c'_1 \le c'_2$.
	Since $c'_2$ is generated from $M_2$, there must be a maximal element $c''_2 \in \delta(M_2, a)$ such that $c'_2 \le c''_2$.
	By transitivity, $c'_1 \le c''_2$. Thus, $\delta(M_1, a) \lemaj \delta(M_2, a)$.
\end{proof}
Combining \cref{lem:downward-rejection,lem:macro-monotonicity} we have the following.
\begin{corollary}[Preservation of Rejecting Suffixes] \label{cor:rejecting-suffix}
	If $M_1 \lemaj M_2$ and there exists a suffix $w \in \Sigma^*$ such that $\delta(M_2, w)$ is a rejecting macro-state, then $\delta(M_1, w)$ is also a rejecting macro-state.
\end{corollary}

Define the initial macro-state by
$M_0=\Max\{c_I\mid I\in\cI\}$.
Algorithm~\ref{alg:universality} starts from $M_0$, representing all initial alternatives, and tests rejection before pruning. If a previously expanded macro-state $M'$ satisfies $M'\lemaj M$, the algorithm does not expand $M$: by \cref{cor:rejecting-suffix}, every suffix rejected from $M$ is also rejected from $M'$. Thus, if a rejected word can be found by continuing from \(M\), one can also be found by continuing from \(M'\), although its prefix may differ. This initialization also handles $\cI=\emptyset$ and $\emptyset\in\cI$.

\begin{algorithm}[H]
	\caption{\textsc{Universality}$(\cA)$}
	\label{alg:universality}
	\begin{algorithmic}[1]
		\Require AOCN $\cA=\tup{Q,\Sigma,\cI,\Delta,F}$
		\Ensure \textbf{true} iff $\Lsum(\cA)=\Sigma^*$
		\State $M_0\gets\Max\{c_I\mid I\in\cI\}$
		\State$W\gets\{M_0\}$ \Comment{Worklist of macro-states}
		\State $V \gets \emptyset$ \Comment{Visited macro-states}
		\While{$W$ is not empty}
		\State Pop $M$ from $W$
		\If{$\left( \forall c \in M, \Act(c)\cap (Q\setminus F)\neq \emptyset \right)$}
		\Return \textbf{false} \Comment{Rejecting macro-state found}
		\EndIf
		\If{$\exists M' \in V$ s.t. $M' \lemaj M$}
		\State \textbf{continue} \Comment{Rejecting suffixes are also rejected from $M'$}
		\EndIf
		\State $V \gets V \cup \{M\}$
		\For{$a \in \Sigma$}
		\State Push $\delta(M,a)$ to $W$
		\EndFor
		\EndWhile
		\Return \textbf{true}
	\end{algorithmic}
\end{algorithm}

We can now prove \cref{thm:universality-decidability}.
\begin{proof}
Let $C_w$ be the set of configurations reachable from some initial configuration after reading $w$. By induction on $|w|$, using monotonicity and the definition of $\Max$, we have $\delta(M_0,w)=\Max(C_w)$. Indeed, every successor of a discarded configuration is dominated by a successor of a retained one, and every retained successor belongs to $C_{wa}$. Since comparable configurations have equal support, $C_w$ contains an accepting configuration exactly when $\Max(C_w)$ does. Thus
$w\notin\Lsum(\cA)$ if and only if $\delta(M_0,w)$ is rejecting.
Every generated macro-state has the form $\delta(M_0,w)$, so returning false is sound.

Suppose the algorithm returns true. Then $M_0\in V$, and for every $M\in V$ and $a\in\Sigma$ there is $M'\in V$ with $M'\lemaj\delta(M,a)$: the successor was either added to $V$ or pruned using such an $M'$. If a rejected word exists, choose $M\in V$ and a shortest $w$ such that $\delta(M,w)$ is rejecting. Since rejection is tested before insertion into $V$, write $w=av$. By \cref{cor:rejecting-suffix}, $M'\lemaj\delta(M,a)$ implies that $\delta(M',v)$ is rejecting, contradicting the minimality of $|w|$. This proves completeness.

Let $M_0,M_1,\ldots$ now denote the macro-states in insertion order in $V$. The pruning test ensures $M_i\not\lemaj M_j$ whenever $i<j$. The following quantitative argument bounds the length of this bad sequence; since each insertion generates only $|\Sigma|$ worklist entries, it also proves termination.

For the quantitative bound, fix $g(x)=2^{(x+2)^3}$ and put $n_0=\max\{2,k,|\cA|,2^k\}$. The initial macro-state has norm at most $n_0$. If $\|M\|\leq r$ with $r\geq n_0$, every successor counter is at most $k(r+|\cA|)$, and there are at most $(k(r+|\cA|)+2)^k$ possible successor configurations. Hence $\|\delta(M,a)\|\leq g(r)$. Before the $i$th expansion, every ancestor of its generating word has already been expanded, so that word has length at most $i$. Consequently $\|M_i\|\leq g^i(n_0)$. By \cref{lem:majoring wqo}, the number of expansions is at most $L=H_g(k,n_0)$, a Hyper-Ackermannian bound in the encoded input size.

It remains to bound the work per expansion. Every generated word has length at most $L$. Total counter value starts at zero and increases by at most $k|\cA|$ per letter under $\SUM$, so all generated counters are at most $C=Lk|\cA|$. A macro-state therefore has at most $(C+2)^k$ members. For each member and letter, enumerate at most $(|\Delta|+1)^k(C+|\cA|+1)^{k^2}$ transition and allocation choices, compute the successors, and retain their maximal elements by pairwise comparison. Rejection and majoring tests also take polynomial time in the explicitly stored sets. At most $1+|\Sigma|L$ worklist entries are generated, and the visited set has at most $L$ members. The resulting total overhead is elementary in $L$ and the input size, and hence preserves the Hyper-Ackermannian bound.
\end{proof}

\subsubsection{Universality under MIN Semantics}
\label{app:decision-min-universality}                                          
We now turn our attention to the $\MIN$ semantics, and show that a different algorithm allows us to solve universality in Ackermannian complexity.
Fix an AOCN $\cA=\tup{Q,\Sigma,\cI,\Delta,F}$. 
	
	We use the requirement vectors and monotone maps $\Phi_a$ from \cref{def:requirement-vector}. By the equivalence of $\TREE$ and $\MIN$ semantics, the {run tree} interpretation also characterizes acceptance from $\MIN$ configurations.
	
	\begin{lemma}
		\label{lem:min-suffix-requirements}
		A word $w$ is $\MIN$-accepted from a configuration $c\in\nat_\bot^Q$ if and only if $c(q)\geq R_q(w)$ for every $q\in\Act(c)$.
	\end{lemma}
	\begin{proof}
		The configuration-level equivalence established in the proof of \cref{thm: tree=min} says that $c$ admits an accepting $\MIN$ run over $w$ exactly when each $(q,c(q))$, for $q\in\Act(c)$, admits an accepting {run tree} over $w$. By \cref{lem:tree-suffix-requirements}, this is equivalent to the stated inequalities. This also covers empty support, for which both conditions hold vacuously.
	\end{proof}

The requirement space $\Ninf^Q$ is equipped with the componentwise order $\leq$ from \cref{def:requirement-vector}. It is well-quasi-ordered: in any infinite sequence, some fixed set of infinite coordinates occurs infinitely often, and Dickson's lemma applied to the remaining coordinates gives an increasing pair. The complexity argument below uses only finite basis vectors, so no length bound for vectors with infinite coordinates is needed.

By \cref{lem:min-suffix-requirements}, the initial configuration $c_I$ accepts $w$ exactly when $R_q(w)=0$ for every $q\in I$;
states outside $I$ impose no condition. Dually, $w$ is \emph{rejected} from
every initial configuration exactly when $R(w)$ belongs to the
following upward-closed set of requirement vectors:
$T=\{x\in \Ninf^Q: \forall I\in\cI\ \exists q\in I\text{ such that }x(q)\ge1\}$.
All upward closures in this subsubsection are taken with respect to $\Ninf^Q$.

In order to maintain a finite representation of any upward-closed set $U$ we work with, we describe the set with a \emph{basis}: a finite set $B$ such that $\Up(B)=U$. Of particular interest are bases whose vectors are incomparable (indeed, if a basis contains two comparable vectors, we can remove the higher one without affecting the upward closure). We call such bases \emph{minimal}. Note that the minimal {basis} of an upward-closed set is finite, since $\Ninf^Q$ is well-quasi-ordered.

Specifically, in order to compute a basis $B_0$ for $T$, 
enumerate the vectors $b\in\{0,1\}^Q$ for which every initial support $I\in\cI$
contains a state $q$ with $b(q)=1$, and retain the componentwise minimal vectors.
For example, if $Q=\{p,q,r\}$ and
$\cI=\{\{p,q\},\{q,r\}\}$, then
$B_0=\{(0,1,0),(1,0,1)\}$, with coordinates ordered as $(p,q,r)$:
either a positive requirement at {$q$ or} positive requirements at both $p$ and {$r$ prevent} acceptance from both initial supports.
If $\cI=\emptyset$, then $B_0=\{\overline 0\}$ (and indeed, all words are rejected);
if $\emptyset\in\cI$, then $B_0=\emptyset$ (and indeed, all words are accepted).

For $w=a_1\cdots a_\ell$, \cref{def:requirement-vector} gives $R(w)=\Phi_{a_1}(\cdots\Phi_{a_\ell}(R(\varepsilon))\cdots)$. Therefore
$R(w)\in T$ if and only if $R(\varepsilon)\in\Phi_{a_\ell}^{-1}\bigl(\cdots\Phi_{a_1}^{-1}(T)\cdots\bigr)$.
We compute all such preimages by repeatedly adding predecessors under every $\Phi_a$, starting from $T$. The following lemma computes a finite basis $P_a(b)$ for $\Phi_a^{-1}(\Up\{b\})$ and bounds its coordinates. Although requirement vectors may contain infinity, all basis vectors used by this algorithm will be finite.

\begin{lemma}[Predecessor basis]
	\label{lem:min-requirement-predecessors}
	For every $a\in\Sigma$ and $b\in\nat^Q$ we can compute a
	finite set $P_a(b)\subseteq\nat^Q$ such that 
	$\Phi_a^{-1}(\Up\{b\})=\Up P_a(b)$ and $
	\|v\|_\infty\le\|b\|_\infty+|\cA|$ for every $v\in P_a(b)$.
\end{lemma}
\begin{proof}
	By \cref{def:min-requirement-vector}, the condition $\Phi_a(x)\ge b$ is equivalent to
	$\sum_{p\in S_q}x(p)\ge b(q)+z_q$ for every transition $(q,a,S_q,z_q)\in\Delta$ with $b(q)>0$ (coordinates with $b(q)=0$ impose no condition). 

Let $C=\|b\|_\infty+|\cA|$ and cap each coordinate at $C$, obtaining the finite vector $\widehat x(p)=\min\{x(p),C\}$, where $\min\{\infty,C\}=C$. Each required sum is either unchanged or remains at least $C$, which is at least its required bound $b(q)+z_q$. Thus $\Phi_a(x)\geq b$ implies $\Phi_a(\widehat x)\geq b$.

Enumerate the solutions in $\{0,\ldots,C\}^Q$ and retain their minimal elements as $P_a(b)$. The truncation argument shows that every solution lies above a retained one; conversely, monotonicity of $\Phi_a$ makes every vector above a retained solution a solution. Hence $\Phi_a^{-1}(\Up\{b\})=\Up P_a(b)$, with the claimed bound.
\end{proof}

We can now describe our universality algorithm (\cref{alg:min-universality}). Intuitively, starting from $B_0$ (the basis for $T$), we inductively define for every $i\ge 0$
$B_{i+1}=\Min(B_i\cup\bigcup_{a\in\Sigma}\bigcup_{b\in B_i}P_a(b))$.
By definition, the sets $\Up B_i$ form an increasing sequence with respect to containment. After $i$ rounds, $R(\varepsilon)\in\Up B_i$ exactly when some word of length at most $i$ is rejected. We prove this invariant and termination below.

\begin{algorithm}[H]
	\caption{\textsc{MIN-Universality}$(\cA)$}
	\label{alg:min-universality}
	\begin{algorithmic}[1]
		\Require AOCN $\cA=\tup{Q,\Sigma,\cI,\Delta,F}$
		\Ensure \textbf{true} iff $\Lmin(\cA)=\Sigma^*$
		\State $B'\gets B_0$
		\Repeat
		\State $B\gets B'$
		\For{$a\in\Sigma$ and $b\in B$}
		\State $B'\gets B'\cup P_a(b)$
		\EndFor
		\State $B'\gets\MinBasis(B')$
		\Until{$B=B'$}
		\Return $\neg\left(\exists b\in B:\ b\le R(\varepsilon)\right)$
	\end{algorithmic}
\end{algorithm}

\begin{theorem}
	\label{thm:min-universality-upper}
	The universality problem for AOCNs under MIN semantics is
	decidable in Ackermannian time.
\end{theorem}

\begin{proof}
Let $U_i=\Up B_i$ be the set represented by the basis after $i$ rounds. Initially, $U_0=T$. We first explain what one round adds. By \cref{lem:min-requirement-predecessors}, a vector $x$ lies above some element of $P_a(b)$ exactly when $\Phi_a(x)\geq b$. Thus, adding $P_a(b)$ for every $b\in B_i$ adds precisely the vectors $x$ for which $\Phi_a(x)\in U_i$. The algorithm does this for every letter $a$, while retaining the vectors already represented by $B_i$. Taking minimal elements changes only the basis, not the represented set. Consequently,
$U_{i+1}=U_i\cup\bigcup_{a\in\Sigma}\Phi_a^{-1}(U_i)$.
In other words, $x\in U_{i+1}$ exactly when either $x\in U_i$, or one application of some $\Phi_a$ takes $x$ into $U_i$. Since $U_0=T$, induction shows that $x\in U_i$ exactly when at most $i$ such applications can take $x$ into $T$.

Now take $x=R(\varepsilon)$. The identity $\Phi_a(R(w))=R(aw)$ says that each application prepends one letter to the word whose requirements we have computed. Hence the vectors obtainable from $R(\varepsilon)$ by at most $i$ applications are exactly the vectors $R(w)$ with $|w|\leq i$. By the definition of $T$, we have $R(w)\in T$ exactly when $w$ is rejected from every initial configuration. Therefore $R(\varepsilon)\in U_i$ exactly when some word of length at most $i$ is rejected.

Once the basis stops changing, no later round adds any vectors. The set then represents the same test for words of every finite length. Thus a rejected word exists exactly when $R(\varepsilon)\in\Up B$, or equivalently when $b\leq R(\varepsilon)$ for some $b\in B$. The algorithm returns the negation of this condition, so it returns true exactly when the automaton is universal. Finally, $R_q(\varepsilon)=0$ for $q\in F$ and $R_q(\varepsilon)=\infty$ otherwise. Since every $b\in B$ is finite, the test $b\leq R(\varepsilon)$ amounts to checking $b(q)=0$ for every $q\in F$.

It remains to prove termination and the complexity bound.
Every vector in $B_0$ has norm at most one, and
\cref{lem:min-requirement-predecessors} gives
$\|b\|_\infty\le1+i|\cA|$ for every $b\in B_i$.
At each strict iteration choose
$b_i\in B_{i+1}\setminus\Up B_i$.
For $i<j$, the vector $b_i$ belongs to $\Up B_j$.
Hence $b_i\le b_j$ would imply $b_j\in\Up B_j$,
contrary to its choice. The witnesses therefore form a bad
sequence in $\nat^Q$, with
$\|b_i\|_\infty\le1+(i+1)|\cA|$.
Dickson's lemma rules out infinitely many strict iterations. For a uniform quantitative bound, put $n_0=2+k+|\cA|$ and use the fixed elementary control function $f(x)=x^2+1$. Then $\|b_i\|_\infty\leq1+(i+1)|\cA|<f(n_0+i)$. The controlled bad-sequence bounds of~\cite{figueira2011ackermannian} therefore give an Ackermannian bound in the encoded input size, with $k$ variable and $n_0$ at most exponential in that size.

For the running time, let $L$ be the Ackermannian bound on the
number of strict iterations obtained above. We use one bound
for the entire computation: every vector examined, including
candidates in the final iteration, lies in
$\{0,\ldots,1+(L+1)|\cA|\}^Q$.
This box contains at most $(2+(L+1)|\cA|)^{|Q|}$ vectors.
To compute $B_{i+1}$, for each $a\in\Sigma$ and $b\in B_i$
we check which vectors in the box satisfy the inequalities
of \cref{lem:min-requirement-predecessors}. We then collect the
solutions together with $B_i$ and compare every pair, keeping
only the minimal vectors. Since $B_i$ also lies in the box,
the time needed for these checks and comparisons is polynomial
in the number of vectors in the box and the input size.
The box size is elementary in $L$ and the input size, so the
same holds for the cost of all $L+1$ iterations and initialization.
This elementary overhead on the Ackermannian bound $L$ still
gives an Ackermannian total running time.
\end{proof}

Trace universality for OCNs is Ackermann-hard already with initial counter zero~\cite{Hofman2018}. A trace is a word admitting a valid run, so making every state accepting turns this into our language-universality problem. OCNs are AOCNs with one initial state and singleton successor sets; their $\SUM$ and $\MIN$ runs coincide. Thus the lower bound applies under both semantics. Together with \cref{thm:min-universality-upper}, it yields the following result for $\MIN$.

This proves \cref{cor:min-universality-complete}.

\end{document}